\documentclass[11pt]{article}

\usepackage[margin=1in]{geometry}
\usepackage[T1]{fontenc}
\usepackage{lmodern}
\usepackage{microtype}
\usepackage{amsmath,amssymb,mathtools}
\usepackage{amsthm}
\usepackage{enumitem}
\usepackage{booktabs}
\usepackage[dvipsnames]{xcolor}
\usepackage{tikz}
\usetikzlibrary{arrows.meta,calc,decorations.pathreplacing,decorations.pathmorphing,fit,positioning,shapes.geometric}
\usepackage[numbers]{natbib}
\usepackage{hyperref}
\hypersetup{
  colorlinks=true,
  pdfpagemode=UseNone,
  citecolor=OliveGreen,
  linkcolor=NavyBlue,
  urlcolor=Magenta,
  pdfstartview=FitH
}
\usepackage[capitalise,nameinlink]{cleveref}

\theoremstyle{plain}
\newtheorem{theorem}{Theorem}
\newtheorem{claim}[theorem]{Claim}

\newtheorem{lemma}[theorem]{Lemma}
\newtheorem{proposition}[theorem]{Proposition}

\newtheorem{remark}[theorem]{Remark}
\theoremstyle{definition}
\newtheorem{definition}[theorem]{Definition}

\crefname{claim}{Claim}{Claims}
\Crefname{claim}{Claim}{Claims}

\newcommand{\abs}[1]{\left\lvert #1\right\rvert}
\newcommand{\norm}[1]{\left\lVert #1\right\rVert}
\newcommand{\set}[1]{\left\{#1\right\}}
\newcommand{\one}{\mathbf 1}
\newcommand{\e}{\mathrm e}
\newcommand{\eps}{\varepsilon}
\newcommand{\E}{\mathbb E}
\newcommand{\Prb}{\mathbb P}
\newcommand{\NP}{\mathrm{NP}}

\newcommand{\fpras}{\ensuremath{\mathsf{FPRAS}}}

\newcommand{\onto}{\operatorname{onto}}
\DeclareMathOperator{\MaxCut}{MaxCut}
\DeclareMathOperator{\cut}{cut}

\DeclareMathOperator{\diag}{diag}

\title{NP-hardness for Colorings and Antiferromagnetic Potts Models on Bounded-Degree Bipartite Graphs}
\hypersetup{
  pdftitle={NP-hardness for Colorings and Antiferromagnetic Potts Models on Bounded-Degree Bipartite Graphs},
  pdfauthor={Andreas Galanis, Heng Guo, Yuchen He, Daniel Stefankovic, Eric Vigoda}
}

\author{
  Andreas Galanis\thanks{
    Email: \texttt{andreas.galanis@cs.ox.ac.uk},
    Department of Computer Science, University of Oxford,
    Oxford, United Kingdom.}
  \and
  Heng Guo\thanks{
    Email: \texttt{hguo@inf.ed.ac.uk},
    School of Informatics, University of Edinburgh,
    Edinburgh, United Kingdom.}
  \and
  Yuchen He\thanks{
    Email: \texttt{yuchen\_he@sjtu.edu.cn},
    Shanghai Jiao Tong University.}
  \and
  Daniel \v{S}tefankovi\v{c}\thanks{
    Email: \texttt{stefanko@cs.rochester.edu},
    Department of Computer Science, University of Rochester,
    Rochester, NY, USA.}
  \and
  Eric Vigoda\thanks{
    Email: \texttt{vigoda@ucsb.edu},
    University of California, Santa Barbara.
    Supported in part by NSF grant CCF-2147094.}
}
\date{\today}

\begin{document}

\hypersetup{pageanchor=false}
\maketitle

\begin{abstract}
We show that for all integers $\Delta>q\geq 3$, it is NP-hard to
approximate the number of proper $q$-colorings of bipartite graphs with
maximum degree $\leq \Delta$ within an exponential factor.
More generally, we establish the same hardness for the antiferromagnetic
$q$-state Potts model with parameter $B\in[0,1)$ whenever
$\Delta(1-B)>q$.

NP-hardness of approximately counting proper colorings was previously considered unlikely even on bipartite graphs of unbounded degree. In fact,
the problem was widely believed
to have complexity similar to
that of \#BIS (counting independent sets in bipartite graphs), which is
conjectured to be of intermediate approximation complexity.  Our coloring result is therefore surprising and significantly strengthens previous \#BIS-hardness for bipartite colorings that only
applied to $q\leq \frac{\Delta}{2\ln \Delta}$.  The range of $q<\Delta$ is in fact conjectured to be optimal. Our Potts result goes further, establishing NP-hardness for all $q\geq 3$ on bipartite graphs at the same parameter bound where Galanis, \v{S}tefankovi\v{c}, and Vigoda (2015) previously proved hardness only for even $q$ on triangle-free $\Delta$-regular graphs.

The main new ingredient is the notion of a connector gadget which
induces repulsive interactions between vertices on the same side of
the bipartition.  Using it, we first reduce a gap version of MAX-CUT to
approximately counting proper three-colorings of bipartite graphs of
unbounded degree, and then increase the number of colors one at a
time.  Finally, a degree reduction from these instances gives both the
coloring and the Potts results.  As a further ingredient in our proof, the final step uses randomly wired paths between gadgets, allowing us to control their interactions through color frequencies alone, using only a first-moment argument.
\end{abstract}

\newpage
\pagenumbering{roman}
\hypersetup{pageanchor=true}
\setcounter{tocdepth}{2}
\tableofcontents
\newpage
\pagenumbering{arabic}

\section{Introduction}\label{sec:introduction}

For a graph $G=(V,E)$ and integer $q\geq 2$, a (proper) $q$-coloring is an assignment
$\sigma:V\to[q]$ such that for every $\{u,v\}\in E$, $\sigma(u)\ne\sigma(v)$.  Let $Z_q(G)$ be the number of these colorings. More generally, for $B\in[0,1)$, the antiferromagnetic $q$-state Potts model has partition function
\begin{align*}
 Z_{q,B}(G)=\sum_{\sigma:V\to[q]}B^{m(\sigma)},
\end{align*}
where $m(\sigma)$ is the number of edges whose endpoints receive the same color. 
In the typical physics formulation, $B=e^{-\beta}$ for inverse temperature $\beta>0$, with $B=0$ corresponding to the zero-temperature limit. With the convention $0^0=1$, we have $Z_{q,0}(G)=Z_q(G)$. We study the complexity of approximately computing these quantities when the graph is bipartite and has bounded degree.

Since the work of Jerrum~\cite{Jerrum}, there is a natural
conjecture that for $q\ge\Delta+1$ there is a fully polynomial
randomized approximation scheme (\fpras{}) for counting proper
$q$-colorings of all graphs of maximum degree $\Delta$.
On the negative side, Galanis, \v{S}tefankovi\v{c}, and
Vigoda~\cite{GSV:colorings} proved that for even $q$ such that $4\le q<\Delta$, unless
$\mathrm{NP}=\mathrm{RP}$, there is no \fpras{}, and moreover,
no randomized polynomial-time $2^{c n}$-approximation
algorithm for some constant $c>0$  on $n$-vertex triangle-free graphs of maximum degree
at most $\Delta$. The case $q=\Delta$ is considered to be critical 
and there is no clear consensus whether it is NP-hard or has an 
\fpras.\footnote{Given that the phase transition is second order, one might cautiously conjecture 
that the problem remains tractable for $q=\Delta$.}

On the positive side, Jerrum~\cite{Jerrum} established an \fpras{} when $q> 2\Delta$ by proving rapid mixing of the single-site Glauber dynamics.  The rapid-mixing bound was improved to $q>(11/6)\Delta$
by Vigoda~\cite{Vig00}, then to
$q\ge(11/6-\epsilon_0)\Delta$ for an absolute constant
$\epsilon_0>0$ by Chen, Delcourt, Moitra, Perarnau,
and Postle~\cite{CDMPP19}, and finally, to $q\geq 1.809\Delta$ and $\Delta\geq 125$ by Carlson and Vigoda~\cite{CarlsonVigoda25}.
For fixed $\Delta\ge125$, Chen, Feng, Guo, Zhang, and
Zou~\cite{CFGZZ25} also obtained a deterministic fully
polynomial-time approximation scheme when $q\ge1.809\Delta$.
More recently, Li and Oveis Gharan~\cite{LO26} showed rapid
mixing for $q\ge1.7408\Delta$ when $\Delta$ is sufficiently large,
and Yang~\cite{Yan26} showed rapid mixing for $q\ge (1+1/e+\eps)\Delta$ for any constant $\eps>0$ and sufficiently large $\Delta$.

Stronger bounds are known under girth assumptions.
Chen, Liu, Mani, and Moitra~\cite{CLMM23} proved rapid
mixing for $q\ge\Delta+3$ when the girth is sufficiently
large as a function of $\Delta$.
For every fixed $\epsilon>0$ and all sufficiently large
$\Delta$ depending on $\epsilon$, rapid mixing holds
for $q\ge(1+\epsilon)\Delta$ on graphs of girth at least
$7$ by Jain, Mizgerd, and Vigoda~\cite{JMV26}, and on
graphs of girth at least $5$ by Chen and Liu~\cite{CL26}.


For  bipartite graphs, however, the complexity of approximately counting colorings was unclear.
Dyer, Goldberg, Greenhill, and Jerrum~\cite{DGGJ} proved that,
for every fixed $q\ge3$, approximating the number of proper
$q$-colorings of bipartite graphs is \#BIS-hard.
Here, \#BIS is the problem of counting independent sets of a
bipartite graph. Hardness is with respect to
approximation-preserving reductions; in particular, an \fpras{}
for bipartite colorings would yield an \fpras{} for \#BIS.
Galanis, \v{S}tefankovi\v{c}, Vigoda, and
Yang~\cite{GSVY16} established \#BIS-hardness on bipartite graphs
of maximum degree at most $\Delta$ when
$3\le q\le\Delta/(2\log\Delta)$.

The problem \#BIS is conjectured to have intermediate approximation
complexity: to have no \fpras{}, but not to be as hard to
approximate as \#SAT, the problem of counting satisfying
assignments of a CNF formula.
For antiferromagnetic two-spin systems in the tree
non-uniqueness region, Cai, Galanis, Goldberg, Guo, Jerrum,
\v{S}tefankovi\v{c}, and Vigoda~\cite{CGGGJSV16} proved
\#BIS-equivalence on bipartite graphs of bounded maximum degree,
apart from the zero-field Ising model, which has an \fpras{}.
Equivalence means that approximation-preserving reductions
exist in both directions.
Related \#BIS-hardness results were established for the
ferromagnetic $q$-state Potts model, for $q\ge3$, by
Goldberg and Jerrum~\cite{GJ-Potts}.

One might then conjecture that bipartite colorings also
have intermediate approximate counting complexity.
However, a reverse reduction from bipartite colorings to
\#BIS remained unknown, see Liao, Lin, Lu, and Mao~\cite{LLLM19}, and Goldberg and
Jerrum~\cite[Section~6]{GJ14-tree} explicitly highlighted the
absence of an $\mathrm{NP}$-hardness result despite efforts to obtain one.
We show, perhaps surprisingly, that approximating the number
of proper colorings of bipartite graphs is NP-hard, even within
an exponential factor.
This holds despite the fact that a proper coloring of a
bipartite graph can be found in linear time.

\begin{theorem}\label{thm:main}
For every fixed integer $q\ge3$, there is a constant $c>0$
such that, for every integer $\Delta>q$, it is $\mathrm{NP}$-hard to  approximate the number of proper
$q$-colorings of an $n$-vertex bipartite graph of maximum degree
at most $\Delta$ within a factor $\exp(c n)$.
\end{theorem}
This strengthens the previous \#BIS-hardness result \cite{GSVY16} to exponential-factor NP-hardness, while extending the parameter range from $q\leq\Delta/(2\log\Delta)$ to $q<\Delta$. 
This hardness extends to the antiferromagnetic Potts model at positive temperature. 


\begin{theorem}\label{thm:potts}
For every fixed choice of an integer $q\ge3$, a real number $B\in[0,1)$,
and an integer $\Delta$ with $\Delta(1-B)>q$, there is a constant $c>0$ such that
it is $\NP$-hard to approximate $Z_{q,B}(G)$ for an $n$-vertex
bipartite graph $G$ of maximum degree at most $\Delta$ within a factor
$\exp(cn)$.
\end{theorem}

\Cref{thm:potts} extends the hardness result of \cite{GSV:colorings} from even $q$ on triangle-free $\Delta$-regular graphs to all $q\geq 3$ on bipartite graphs, under the same parameter condition $\Delta(1-B)>q$.  Setting $B=0$ recovers \Cref{thm:main}.

The hardness region in \Cref{thm:potts} matches the nonuniqueness regime of the antiferromagnetic Potts model on the infinite $\Delta$-regular tree as established by Wu, Xu and Yang \cite{WXY26}.
Complementary positive results for graphs of maximum degree $\Delta$ were known when $q>2(1-B)\Delta$ by Salas and Sokal~\cite{salas1997absence} (see also Bubley and Dyer~\cite{BubleyDyer}), and for random $\Delta$-regular bipartite graphs when $q\ge 2$ and $\Delta\ge 3$ by Li, Liu, Wang, and Yang~\cite{LLWY26}.

\Cref{sec:overview} explains how \cref{thm:main,thm:potts} follow from
three steps, proved in \cref{sec:ternary,sec:alphabet,sec:compression}.
We first prove hardness for three colors on graphs of unbounded degree,
using a connector gadget that makes vertices on the same side repel
each other.  
In step 2, we add one color at a time while maintaining the hardness. 
Finally we show how to reduce the degree and extend the hardness to the antiferromagnetic Potts model.  In the last step, we join gadgets obtained from random
bipartite graphs by paths whose endpoints are first chosen at random
and then fixed.  A key point is that we then need only the color
frequencies at some vertices of each gadget, rather than their joint
distribution as in~\cite{GSV:colorings}, so a first-moment bound
replaces the more involved second-moment analysis (see
\cref{remark:first-moment}).

\section{Proof overview}\label{sec:overview}

This section explains the three steps used to prove \Cref{thm:main,thm:potts}. We describe the constructions mainly in terms of proper colorings, and extend the final step to the antiferromagnetic Potts model in \cref{sec:compression}. \Cref{sub:overview-three}
introduces the steps and explains how \cref{thm:main,thm:potts} follow from them,
and the remaining subsections describe how each of them is
carried out.

Throughout the proof, fix an integer $q\ge3$. All constants may depend
on $q$. For a graph $F$, we write $V(F)$ and $E(F)$ for its vertex and
edge sets. For every bipartite graph, we fix a partition of its
vertices into two sets with no edges inside either set, and call these
sets its left and right sides.

\subsection{The three steps}\label{sub:overview-three}

Our starting point is a gap version of MAX-CUT. For a graph $F$, let
$\MaxCut(F)$ be the maximum number of edges having endpoints in
different parts of a partition of $V(F)$.

\begin{theorem}[{\cite{AK}}]\label{thm:gap-maxcut}
There is a rational constant $g>0$ such that the following holds.
Given a simple graph $F$ of maximum degree at most three and an integer
$\kappa$, it is $\NP$-hard to decide which of the following holds, under
the promise that one of them does:
\begin{align*}
 \MaxCut(F)\le \kappa
 \quad\text{or}\quad
 \MaxCut(F)\ge \kappa+g\abs{V(F)}.
\end{align*}
\end{theorem}
This follows from the APX-hardness of MAX-CUT on graphs of maximum
degree three~\cite[Theorem~4.2]{AK}.
We call the problem of distinguishing these two cases gap MAX-CUT. To prove \cref{thm:main,thm:potts}, our
goal is to reduce gap MAX-CUT to colorings or the antiferromagnetic Potts model on bipartite graphs with
maximum degree at most $\Delta$. A direct reduction meets two obstacles.

\begin{itemize}
\item \emph{Encoding a cut.} The most direct encoding of a MAX-CUT
instance $F$ would use its edges as edges of the coloring instance,
since an edge favors different colors at its endpoints just as a max cut
favors different sides. But $F$ may contain odd cycles, so some of its
edges must be replaced by gadgets that produce the required
interaction. However, a simple gadget between vertices on the same side, such as a path of length two,
does the opposite and favors equal colors. We therefore need to
construct a special gadget, called a \emph{connector}, that produces
the antiferromagnetic interaction needed for a cut, and a gadget,
called a \emph{block}, that represents a vertex of $F$ and whose colorings
fall into two \emph{states} corresponding to the two sides of a cut.
\item \emph{The degree bound.} The graph we construct must have
maximum degree at most $\Delta$, but each block has to meet many
connectors. Indeed, a single connector produces only a weak
interaction, so each edge of $F$ needs many copies of it. The simple
blocks we use have degree growing with the number of connectors they
meet. We therefore first
prove hardness for graphs of unbounded degree, and then deal with the
degree bound separately.
\end{itemize}
We thus organize the proof in three steps and the last two use linear reductions
in the following sense.  For a graph $H$, let
$s(H)=\abs{V(H)}+\abs{E(H)}$.  For real numbers $X,Y\ge0$ and $t\ge0$,
write $X=\e^{\pm t}Y$ if $\e^{-t}Y\le X\le\e^tY$.  For a counting
problem $\mathcal P$ on graphs, let $Z_{\mathcal P}(H)$ denote the
quantity to be computed on an instance $H$.

\begin{definition}[Linear reduction]\label{def:linear-reduction}
We write $\mathcal P\preccurlyeq_{\rm lin}\mathcal Q$ if, for every
fixed $\eta>0$, a deterministic polynomial-time algorithm maps each
instance $I$ of $\mathcal P$ to an instance $J$ of $\mathcal Q$, and
also outputs a positive rational number $c(I)$, with
\begin{align}\label{eq:linear-reduction}
 s(J)\le C s(I)
 \qquad\text{and}\qquad
 Z_{\mathcal Q}(J)=\e^{\pm\eta s(I)}c(I)Z_{\mathcal P}(I)
\end{align}
for a constant $C$ depending only on $\eta$.
\end{definition}

The following lemma is straightforward.

\begin{lemma}[Composition]\label{lem:lin-composition}
If $\mathcal P\preccurlyeq_{\rm lin}\mathcal Q$ and
$\mathcal Q\preccurlyeq_{\rm lin}\mathcal R$, then
$\mathcal P\preccurlyeq_{\rm lin}\mathcal R$.
\end{lemma}

Let $\#\mathrm{BipCol}(p)$ denote the problem of computing $Z_p(H)$ for a bipartite graph $H$, and let $\#\mathrm{BipCol}(p,\Delta)$ denote its restriction to graphs of maximum degree at most $\Delta$. For a fixed $B\in[0,1)$, let $\#\mathrm{Potts}(q,B,\Delta)$ denote the problem of computing $Z_{q,B}(H)$ for a bipartite graph $H$ of maximum degree at most $\Delta$. Thus $\#\mathrm{Potts}(q,0,\Delta)=\#\mathrm{BipCol}(q,\Delta)$. In the notation above, $Z_{\mathcal P}(H)$ is $Z_p(H)$ for the coloring problems and $Z_{q,B}(H)$ for the Potts problem.

The three steps in the reduction are summarized in the following chain:
\begin{multline*}
 \text{gap MAX-CUT}
 \ \longrightarrow\ \#\mathrm{BipCol}(3)
 \ \preccurlyeq_{\rm lin}\ \#\mathrm{BipCol}(4)
 \ \preccurlyeq_{\rm lin}\ \cdots\\
 \preccurlyeq_{\rm lin}\ \#\mathrm{BipCol}(q)
 \ \preccurlyeq_{\rm lin}\ \#\mathrm{Potts}(q,B,\Delta).
\end{multline*}
The first step reduces gap MAX-CUT to approximating $Z_3$, by
constructing blocks and connectors with three colors.  The second
step is a linear reduction that adds one color, and is applied $q-3$
times.  These two steps are stated in the following two propositions,
and their detailed analysis is given in
\cref{sec:ternary,sec:alphabet}, respectively.

\begin{proposition}[Hardness for three colors]\label{prop:overview-ternary}
There is a constant $\eps>0$ such that the following holds. A
polynomial-time algorithm that, given an instance $H$ of
$\#\mathrm{BipCol}(3)$, outputs a number $\widehat Z$ with
$\widehat Z=\e^{\pm\eps s(H)}Z_3(H)$, yields a polynomial-time
algorithm for gap MAX-CUT.
\end{proposition}

\begin{proposition}[Increasing the number of colors]\label{prop:overview-lift}
For every integer $p\ge3$,
$\#\mathrm{BipCol}(p)\preccurlyeq_{\rm lin}\#\mathrm{BipCol}(p+1)$.
\end{proposition}

The graphs produced by these two steps may have vertices of large
degree.  The third step is a linear reduction that replaces all
vertices of large degree and produces a graph of maximum degree at most
$\Delta$. We
state the third step in the following proposition,
and its detailed analysis is given in \cref{sec:compression}.

\begin{proposition}[Reducing the degree]\label{prop:overview-compress}
For every integer $q\ge3$, real $B\in[0,1)$, and integer
$\Delta$ with $\Delta(1-B)>q$,
$\#\mathrm{BipCol}(q)\preccurlyeq_{\rm lin}\#\mathrm{Potts}(q,B,\Delta)$.
In particular, when $B=0$ and $\Delta=q+1$,
$\#\mathrm{BipCol}(q)\preccurlyeq_{\rm lin}\#\mathrm{BipCol}(q,q+1)$.
\end{proposition}

With the three propositions above, we can now prove
\cref{thm:main,thm:potts}.

\phantomsection\label{proof:main}
\begin{proof}[Proof of \cref{thm:main,thm:potts}]
We prove \cref{thm:potts}.  \Cref{thm:main} then follows from the case
$B=0$ and $\Delta=q+1$, since a graph of maximum degree at most
$q+1$ has maximum degree at most $\Delta$ for every $\Delta>q$.

By \cref{prop:overview-lift,prop:overview-compress,lem:lin-composition},
$\#\mathrm{BipCol}(3)\preccurlyeq_{\rm lin}\#\mathrm{Potts}(q,B,\Delta)$.
Let $\eps$ be given by \cref{prop:overview-ternary}, let $C$ be the
constant in \eqref{eq:linear-reduction} of this linear reduction for
$\eta=\eps/2$, and put $c=\eps/(2C)$.  These constants depend only on
$q$, $B$ and $\Delta$.

Suppose that a polynomial-time algorithm approximates $Z_{q,B}(G)$
for an $n$-vertex bipartite graph $G$ of maximum degree at most
$\Delta$ within a factor $\exp(cn)$.  Given an instance $H$ of
$\#\mathrm{BipCol}(3)$, the reduction for $\eta=\eps/2$ outputs an
instance $G$ of $\#\mathrm{Potts}(q,B,\Delta)$ and a rational
$c(H)$ with $s(G)\le Cs(H)$ and
$Z_{q,B}(G)=\e^{\pm(\eps/2)s(H)}c(H)Z_3(H)$.  Let $\widehat Z$ be
the output of the algorithm on $G$.  Since $\abs{V(G)}\le s(G)\le
Cs(H)$, we have $\widehat Z=\e^{\pm(\eps/2)s(H)}Z_{q,B}(G)$, and
hence $\widehat Z/c(H)=\e^{\pm\eps s(H)}Z_3(H)$.  This estimate is
computed in polynomial time, so by \cref{prop:overview-ternary} we
obtain a polynomial-time algorithm for gap MAX-CUT.  This proves \cref{thm:potts}.
\end{proof}

\subsection{Hardness for three colors}\label{sub:overview-ternary}

In this subsection, we explain how \cref{prop:overview-ternary} is
proved.  
Given a graph $F$ of maximum degree at most three, we
construct a bipartite graph $H_3(F)$ whose number of proper
$3$-colorings reflects the maximum cut of $F$.  
Without loss of
generality, we may assume that $F$ has no isolated vertices. 

\paragraph{The block.}
The graph $H_3(F)$ contains two \emph{reference vertices}, $u_L$ on the
left and $u_R$ on the right, joined by an edge.  We may consider
only the colorings $\sigma$ with $\sigma(u_L)=1$
and $\sigma(u_R)=2$.  Indeed, by the symmetry of the colors, every
ordered pair of distinct colors on $(u_L,u_R)$ occurs in the same
number of proper colorings, so $Z_3(H_3(F))$ is $6$ times the number of
these colorings.

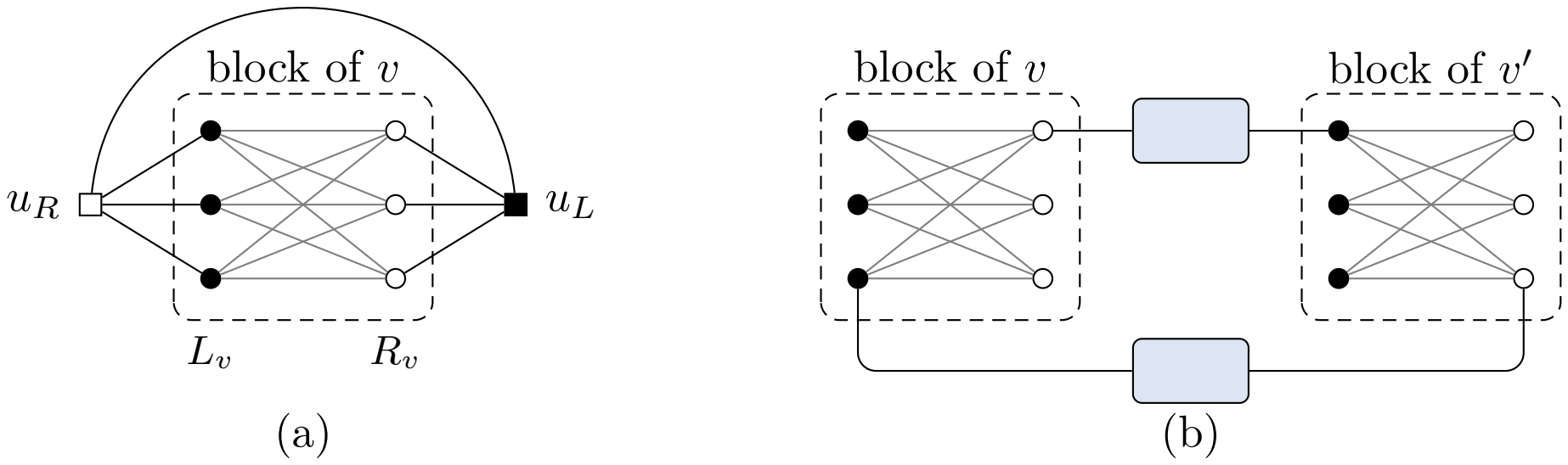
\begin{figure}[ht]
\centering
\begin{tikzpicture}[scale=0.72,
  lv/.style={circle,draw,fill=black,inner sep=1.5pt},
  rv/.style={circle,draw,fill=white,inner sep=1.5pt},
  lref/.style={rectangle,draw,fill=black,inner sep=2.4pt},
  rref/.style={rectangle,draw,fill=white,inner sep=2.4pt},
  link/.style={draw,rounded corners=2pt,fill=NavyBlue!12,
               minimum width=0.9cm,minimum height=0.5cm,inner sep=2pt},
  every node/.style={font=\small}]
 \begin{scope}
  \foreach \i in {1,2,3}{
    \node[lv] (l\i) at (0,2.4-0.8*\i) {};
    \node[rv] (r\i) at (2.0,2.4-0.8*\i) {};}
  \foreach \i in {1,2,3}{\foreach \j in {1,2,3}{\draw[gray] (l\i)--(r\j);}}
  \node[rref,label=left:$u_R$] (R) at (-1.3,0.8) {};
  \node[lref,label=right:$u_L$] (Z) at (3.3,0.8) {};
  \foreach \i in {1,2,3}{\draw (R)--(l\i); \draw (Z)--(r\i);}
  \draw (R) .. controls (-1.0,3.6) and (3.0,3.6) .. (Z);
  \draw[densely dashed,rounded corners=4pt] (-0.4,-0.45) rectangle (2.4,2.0);
  \node at (1.0,2.3) {block of $v$};
  \node[font=\footnotesize] at (0,-0.8) {$L_v$};
  \node[font=\footnotesize] at (2.0,-0.8) {$R_v$};
  \node at (1.0,-1.7) {(a)};
 \end{scope}
 \begin{scope}[xshift=7.0cm]
  \foreach \b/\lab/\x in {v/v/0,w/v'/5.2}{
    \foreach \i in {1,2,3}{
      \node[lv] (\b l\i) at (\x,2.4-0.8*\i) {};
      \node[rv] (\b r\i) at (\x+2.0,2.4-0.8*\i) {};}
    \foreach \i in {1,2,3}{\foreach \j in {1,2,3}{\draw[gray] (\b l\i)--(\b r\j);}}
    \draw[densely dashed,rounded corners=4pt] (\x-0.4,-0.45) rectangle (\x+2.4,2.0);
    \node at (\x+1.0,2.3) {block of $\lab$};}
  \node[link] (K1) at (3.6,1.6) {};
  \draw (vr1)--(K1)--(wl1);
  \node[link] (K2) at (3.6,-1.0) {};
  \draw[rounded corners=4pt] (wr3)--(7.2,-1.0)--(K2)--(0,-1.0)--(vl3);
  \node at (3.6,-1.7) {(b)};
 \end{scope}
\end{tikzpicture}
\caption{(a)~The block of a vertex $v$ of $F$, drawn with only three
terminals on each side.  The squares are the reference vertices.
(b)~The two connectors for an edge $\{v,v'\}$ of $F$, drawn as boxes.
Reference vertices are omitted.  In all figures, black vertices lie on
the left side and white vertices on the right side.}
\label{fig:overview-block}
\end{figure}

A vertex $v$ of $F$ is represented by a \emph{block}, which consists of
a set $L_v$ of left vertices and a set $R_v$ of right vertices of the
same size, called \emph{terminals}.  The block has the following two
kinds of edges, shown in \cref{fig:overview-block}(a):
\begin{itemize}
\item Every vertex of $L_v$ is joined to every vertex of $R_v$.
\item Every vertex of $L_v$ is joined to $u_R$, and every vertex of
$R_v$ is joined to $u_L$.
\end{itemize}
With the colors of the reference vertices fixed as above, the vertices
of $L_v$ can only use the colors $1$ and $3$, and the vertices of $R_v$
only the colors $2$ and $3$.  Every proper coloring belongs to at least
one of the following two sets, called the \emph{states} at $v$.
\begin{itemize}
\item[] \emph{State $0$:} every vertex of $R_v$ has color $2$, and the
vertices of $L_v$ have colors in $\{1,3\}$.
\item[] \emph{State $1$:} every vertex of $L_v$ has color $1$, and the
vertices of $R_v$ have colors in $\{2,3\}$.
\end{itemize}
The two states overlap in the colorings in which every vertex of $L_v$
has color $1$ and every vertex of $R_v$ has color $2$.  We handle the
error caused by this overlap in \cref{sec:ternary}.

\paragraph{The connector.}
Consider an edge $\{v,v'\}$ of the MAX-CUT instance $F$.  We join a
vertex of $R_v$ to a vertex of $L_{v'}$ by a gadget called a
\emph{connector}, and a vertex of $R_{v'}$ to a vertex of $L_v$ by another
connector, as shown in \cref{fig:overview-block}(b).  We want the two
connectors together to favor different states at the blocks of $v$ and
$v'$.

Consider one connector, joining $x\in R_v$ to $y\in L_{v'}$.  The
vertices of $L_v$ can use the color $3$ only in state $0$ of $v$, and
$y$ only in state $0$ of $v'$.  So to favor different states, we want
$y$ and the vertices of $L_v$, which lie on the same side, to repel
each other in the color $3$. If we consider the simplest case, a single edge between $x$ and $y$, then $\sigma(y)=3$ forces
$\sigma(x)=2$, which leaves the color $3$ available to the vertices of
$L_v$, the opposite of what we want. 

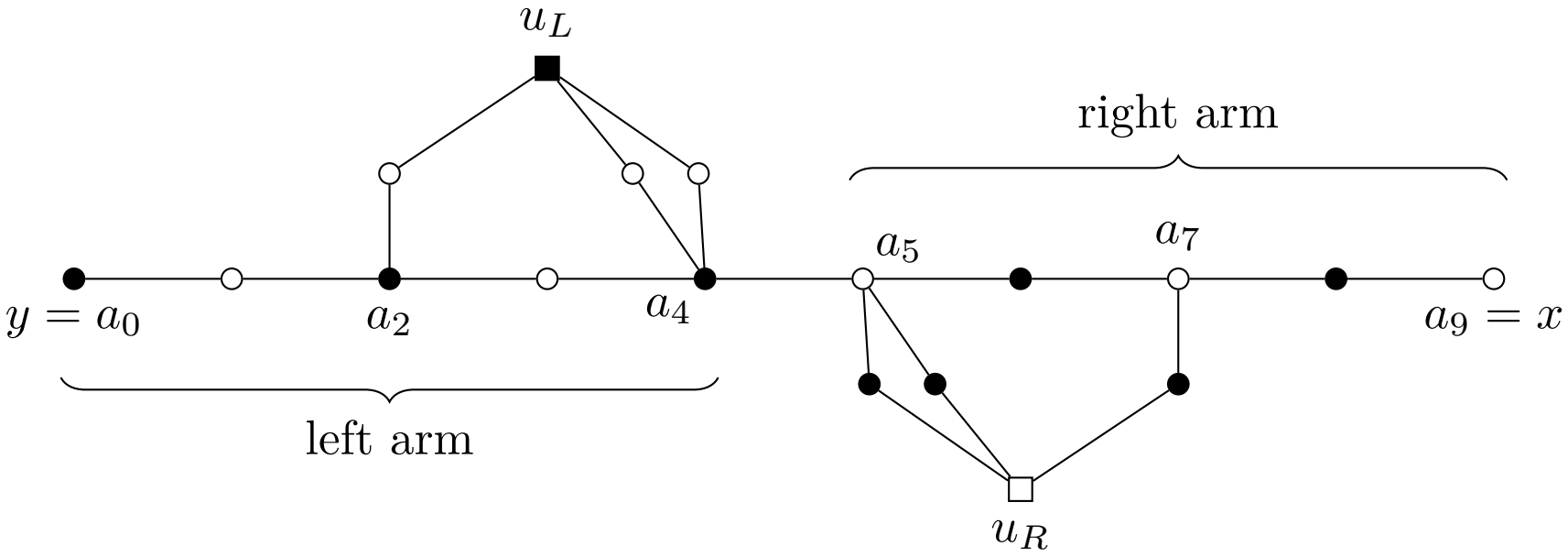
\begin{figure}[ht]
\centering
\begin{tikzpicture}[scale=0.95,
  lv/.style={circle,draw,fill=black,inner sep=1.5pt},
  rv/.style={circle,draw,fill=white,inner sep=1.5pt},
  lref/.style={rectangle,draw,fill=black,inner sep=2.4pt},
  rref/.style={rectangle,draw,fill=white,inner sep=2.4pt},
  every node/.style={font=\small}]
  \foreach \k in {0,...,9}{
    \pgfmathtruncatemacro{\pr}{mod(\k,2)}
    \ifnum\pr=0 \node[lv] (v\k) at (1.2*\k,0) {};
    \else \node[rv] (v\k) at (1.2*\k,0) {}; \fi}
  \node[below=2pt] at (v0) {$y=a_0$};
  \node[below=2pt] at (v9) {$a_9=x$};
  \node[below=2pt] at (v2) {$a_2$};
  \node[anchor=north east,inner sep=1pt] at ($(v4)+(-0.05,-0.08)$) {$a_4$};
  \node[anchor=south west,inner sep=1pt] at ($(v5)+(0.05,0.08)$) {$a_5$};
  \node[above=2pt] at (v7) {$a_7$};
  \draw (v0)--(v1)--(v2)--(v3)--(v4)--(v5)--(v6)--(v7)--(v8)--(v9);
  \node[rv] (p2) at (1.2*2,0.8) {};
  \node[rv] (p4a) at (1.2*4-0.55,0.8) {};
  \node[rv] (p4b) at (1.2*4-0.05,0.8) {};
  \node[lref,label=above:$u_L$] (Z) at (1.2*3,1.6) {};
  \draw (v2)--(p2)--(Z) (v4)--(p4a)--(Z) (v4)--(p4b)--(Z);
  \node[lv] (q5a) at (1.2*5+0.05,-0.8) {};
  \node[lv] (q5b) at (1.2*5+0.55,-0.8) {};
  \node[lv] (q7) at (1.2*7,-0.8) {};
  \node[rref,label=below:$u_R$] (R) at (1.2*6,-1.6) {};
  \draw (v5)--(q5a)--(R) (v5)--(q5b)--(R) (v7)--(q7)--(R);
  \draw[decorate,decoration={brace,mirror,amplitude=5pt}]
    (-0.1,-0.75)--(1.2*4+0.1,-0.75) node[midway,below=5pt]{left arm};
  \draw[decorate,decoration={brace,amplitude=5pt}]
    (1.2*5-0.1,0.75)--(1.2*9+0.1,0.75) node[midway,above=5pt]{right arm};
\end{tikzpicture}
\caption{The connector.  The squares are the reference vertices.}
\label{fig:overview-connector}
\end{figure}

Instead, our connector is a gadget consisting of $14$ new vertices, which join a left vertex
$y$ to a right vertex $x$ as shown in
\cref{fig:overview-connector}.  It contains a path
$y=a_0,a_1,\ldots,a_9=x$, whose subpaths $a_0,\ldots,a_4$ and
$a_5,\ldots,a_9$ are called the left and right \emph{arms}.  In addition,
$a_2$ and $a_4$ are joined to $u_L$ by one and two paths of length two,
respectively, and $a_5$ and $a_7$ are joined to $u_R$ by two and one
such paths.  We call the middle vertices of these six paths
\emph{leaves}.
This construction has the following two effects.
\begin{itemize}
\item A path of length two gives weight $2$ to equal colors at its ends
and weight $1$ to different ones.  Thus the vertices $a_0,a_2,a_4$ of the left arm tend to carry the same
color, and so do $a_5,a_7,a_9$.
\item A leaf of a vertex $a_i$ of the left arm is adjacent to $a_i$ and
to $u_L$, which has color $1$.  It therefore has two available colors
if $\sigma(a_i)=1$, and only one otherwise.  So the leaves pull the
left arm toward the color $1$, and similarly the right arm toward the
color $2$.
\end{itemize}
The two effects together give the interaction we want. The path of length $9$
alone weakens the negative correlation between $x$ and $y$, but does not reverse it.  With the leaves, $a_4$ and $a_5$ usually have the
colors $1$ and $2$, and the color $3$ at $y$ or $x$ pushes $a_4$ away
from $1$ or $a_5$ away from $2$.  If only $a_5$ is pushed away while
$a_4$ keeps the color $1$, then $a_5$ must take the color $3$.  If both
are pushed away, they have more choices, such as the colors $2$ and
$1$.  So the events $\sigma(x)=3$ and $\sigma(y)=3$ become positively
correlated, and consequently, the events $\sigma(y)=3$ and $\sigma(z)=3$ for $z\in L_v$ become negatively correlated, as desired.

The following lemma, proved in \cref{sub:ternary-connector}, makes the
interaction between the block states precise.

\begin{lemma}\label{lem:block-interaction}
Let $\{v,v'\}$ be an edge of a gap MAX-CUT instance $F$, fix the states at $v$ and $v'$, and
restrict each terminal to the colors allowed by the state of its block.
Let $Z_=$ and $Z_{\ne}$ be the numbers of proper colorings of
the two connectors between the blocks of $v$ and $v'$ when the two
states are equal and when they differ, respectively.  Then $Z_{\ne}/Z_==\theta$ for a constant $\theta>1$.
\end{lemma}

\paragraph{The graph $H_3(F)$.}
Since $\theta$ is a fixed constant, a single pair of connectors produces
only a weak antiferromagnetic interaction.  We therefore place $h$
such pairs on every edge of $F$, for a large constant $h$, using
distinct terminals.  Accordingly, each side of the block of $v$ has
$h\deg_F(v)$ terminals, where $\deg_F(v)$ is the degree of $v$ in $F$.
Every terminal belongs to exactly one connector, and all connectors
share the reference vertices.  This completes the construction of
$H_3(F)$.  

Once the states of all blocks are fixed, the counts of the connectors
multiply.  By \cref{lem:block-interaction}, every edge of $F$ whose
endpoints are in different states then contributes an extra factor
$\theta^h$, which is a strong antiferromagnetic interaction for large
$h$.  The choices of states that form a maximum cut of $F$ then give the
largest contribution.  Since there are only $2^{\abs{V(F)}}$ choices,
this contribution determines $Z_3(H_3(F))$ up to a factor
$2^{\abs{V(F)}}$, so approximating $Z_3(H_3(F))$ within a small
exponential factor decides gap MAX-CUT.  The formal proof is
given in \cref{sub:ternary-count}.

\subsection{Increasing the number of colors}\label{sub:overview-lift}

We now turn to \cref{prop:overview-lift}, and fix an integer $p\ge3$.  Given a bipartite graph $H$,
we construct a bipartite graph $J$ such that $Z_{p+1}(J)$ is close to
$Z_p(H)$ times a factor that can be computed from $H$. 

\begin{figure}[ht]
\centering
\begin{tikzpicture}[scale=0.9,
  lv/.style={circle,draw,fill=black,inner sep=1.5pt},
  rv/.style={circle,draw,fill=white,inner sep=1.5pt},
  rref/.style={rectangle,draw,fill=white,inner sep=2.4pt},
  every node/.style={font=\small}]
  \foreach \i in {0,...,6}{\node[lv] (a\i) at (2.4,0.38*\i) {};}
  \foreach \j in {0,...,5}{\node[rv] (b\j) at (6.0,0.456*\j) {};}
  \foreach \i in {0,...,6}{\foreach \j in {0,...,5}{\draw[gray!60] (a\i)--(b\j);}}
  \node[rref,label=left:$u$] (d) at (0,1.14) {};
  \foreach \i in {0,...,6}{\draw (d)--(a\i);}
  \node[lv,label=right:$x$] (x) at (8.6,1.82) {};
  \foreach \j in {3,4,5}{\draw[thick,NavyBlue] (b\j)--(x);}
  \draw (d) .. controls (0,3.6) and (8.6,3.6) .. (x);
  \draw[densely dashed,rounded corners=4pt] (2.05,-0.3) rectangle (6.35,2.58);
  \node at (2.4,-0.6) {$L_y$};
  \node at (6.0,-0.6) {$R_y$};
  \node[font=\footnotesize] at (4.2,-1.05) {gadget replacing the old right vertex $y$};
\end{tikzpicture}
\caption{The construction at a right vertex $y$ of $H$ with a neighbor
$x$, for $t=3$ and with illustrative sizes of $L_y$ and $R_y$.
The square is the new vertex $u$.}
\label{fig:overview-lift}
\end{figure}
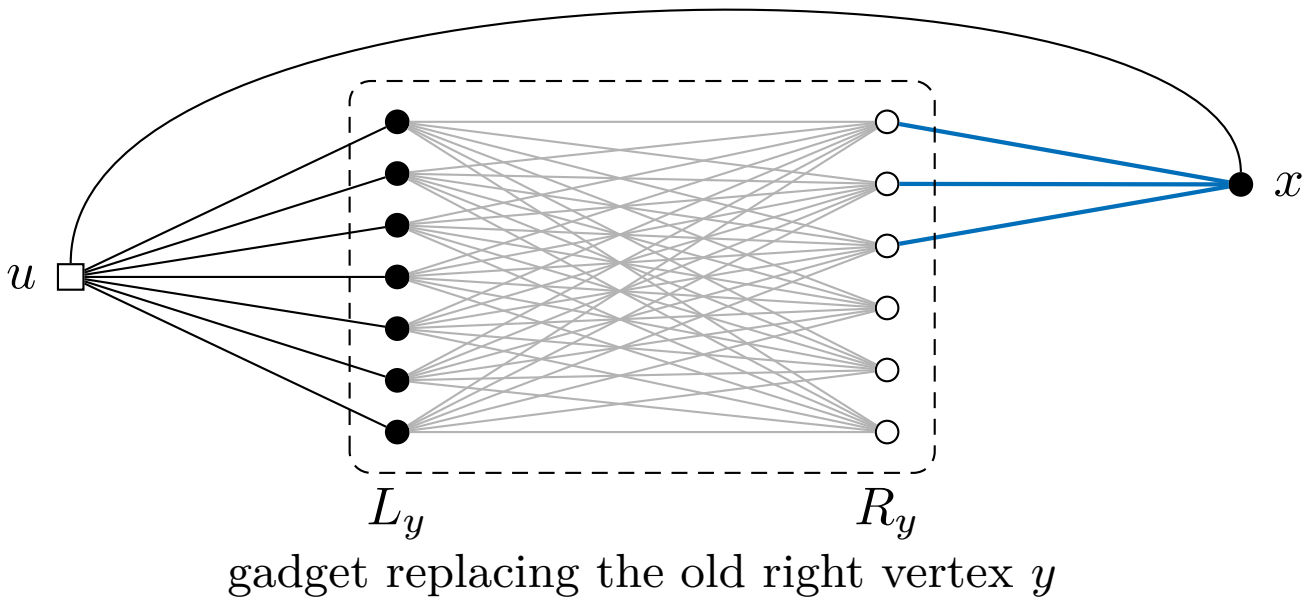

\paragraph{A gadget for every right vertex.}
For a bipartite graph $G$, we write $V_L(G)$ and $V_R(G)$ for its left
and right sides.  Suppose that every vertex of $V_R(H)$ has
degree at most a constant $D_0$ and we will remove this requirement later.  Fix integers $t\ge1$ and $M$ with
$2M\ge tD_0$.  The graph $J$ is obtained from $H$ as follows, as shown
in \cref{fig:overview-lift}.
\begin{itemize}
\item Keep every vertex of $V_L(H)$, add a new right vertex $u$, and
join every vertex of $V_L(H)$ to $u$.
\item Replace every $y\in V_R(H)$ by a gadget, which is a complete
bipartite graph between a set $L_y$ of $(p-1)M$ left vertices and a set
$R_y$ of $2M$ right vertices, and join every vertex of $L_y$ to $u$.
\item For every edge $\{x,y\}\in E(H)$, join $x$ to $t$ vertices of
$R_y$, where different edges of $H$ at $y$ use different vertices of
$R_y$.
\end{itemize}

Fix the color $\sigma(u)$ of $u$.  The vertices of $V_L(H)$ and of every
$L_y$ then use only the other $p$ colors, which we call \emph{active}.
As we show in \cref{sub:lift-gadget}, in most colorings of the gadget
of $y$, the set $L_y$ uses exactly
$p-1$ active colors, and each vertex of $R_y$ can use only the
remaining active color, denoted $j_y$, and the color $\sigma(u)$.
Intuitively, $j_y$ plays the role of the color of $y$ in $H$.  A vertex
of $R_y$ joined to $x\in V_L(H)$ loses the color $j_y$ if $\sigma(x)=j_y$.
So every edge $\{x,y\}$ of $H$ with $\sigma(x)=j_y$ multiplies the
number of colorings by $2^{-t}$, which is a softened version of the
constraint $\sigma(x)\ne j_y$.  The following lemma states this formally. The proof is in
\cref{sub:lift-gadget}.

\begin{lemma}\label{lem:lift-gadget}
Fix an integer $D_0\ge1$ and $\eps>0$.  There are integers $t\ge1$ and $M$ with
$2M\ge tD_0$, and a positive integer $C_M$ depending on $M$, such that the following
holds for every bipartite graph $H$ in which every vertex of $V_R(H)$
has degree at most $D_0$.  The graph $J$ constructed above satisfies
\begin{align*}
 (p+1)C_M^{\abs{V_R(H)}}Z_p(H)\le Z_{p+1}(J)
 \le\e^{\eps s(H)}(p+1)C_M^{\abs{V_R(H)}}Z_p(H).
\end{align*}
\end{lemma}

\paragraph{Splitting right vertices.}
\Cref{lem:lift-gadget} requires the vertices of $V_R(H)$ to have
bounded degree.  Without this bound the reduction would not be linear,
because the gadget of a vertex of degree $k$ has at least $tk$ vertices
on each side, and hence at least $t^2k^2$ edges.  To remove the
requirement, we split the right vertices of $H$ into copies.  Every
$y\in V_R(H)$ of degree $k\ge1$ is replaced by $k$ copies $y_e$, one for
each edge $e$ at $y$, and $y_e$ is joined to the other end of $e$.
Every isolated vertex of $V_R(H)$ keeps a single copy.  We order the
copies of each vertex arbitrarily, and join every two consecutive
copies by $b$ paths of length two through new left vertices, for a
large constant $b$.  Let $\widehat H$ be the resulting graph.  These
paths make two consecutive copies very likely to have the same color,
so the copies of a vertex together represent it.  The following lemma is
proved in \cref{sub:lift-proof}.

\begin{lemma}\label{lem:split}
For every $\eps>0$ there is an integer $b\ge1$ such that the following
holds for every bipartite graph $H$.  Every right vertex
of $\widehat H$ has degree at most $1+2b$,
$s(\widehat H)\le(2+3b)s(H)$, and
\begin{align*}
 (p-1)^{\abs{V_L(\widehat H)}-\abs{V_L(H)}}Z_p(H)\le Z_p(\widehat H)
 \le\e^{\eps s(H)}(p-1)^{\abs{V_L(\widehat H)}-\abs{V_L(H)}}Z_p(H).
\end{align*}
\end{lemma}

\Cref{lem:lift-gadget,lem:split} together give \cref{prop:overview-lift}.

\begin{proof}[Proof of \cref{prop:overview-lift}]
Fix $\eta>0$, and let $H$ be an instance of $\#\mathrm{BipCol}(p)$.
If $H$ has no vertices, we output $J=H$ and $c(H)=1$, so assume that
$V(H)\ne\emptyset$.  First apply \cref{lem:split} with $\eps=\eta/2$.  This gives $b$ and the
graph $\widehat H$, whose right vertices have degree at most $1+2b$.
Then apply \cref{lem:lift-gadget} to $\widehat H$, with $D_0=1+2b$
and $\eps'=\eta/(2(2+3b))$ in place of $\eps$.  This gives $t$, $M$,
$C_M$ and the graph $J$.  Put
$c(H)=(p-1)^{\abs{V_L(\widehat H)}-\abs{V_L(H)}}(p+1)C_M^{\abs{V_R(\widehat H)}}$, a
positive integer computable in polynomial time.  By
\cref{lem:lift-gadget,lem:split},
\begin{align*}
 c(H)Z_p(H)\le(p+1)C_M^{\abs{V_R(\widehat H)}}Z_p(\widehat H)\le Z_{p+1}(J)
 &\le\e^{\eps's(\widehat H)}(p+1)C_M^{\abs{V_R(\widehat H)}}Z_p(\widehat H)\\
 &\le\e^{\eps's(\widehat H)+(\eta/2)s(H)}c(H)Z_p(H)
 \le\e^{\eta s(H)}c(H)Z_p(H),
\end{align*}
where the last step uses $s(\widehat H)\le(2+3b)s(H)$.  The graph $J$
is simple and bipartite, and it is constructed from $H$ in polynomial
time.  It is obtained from $\widehat H$ by adding the vertex $u$ and
replacing every right vertex by a gadget of constant size, so
$s(J)\le C's(\widehat H)\le C'(2+3b)s(H)$ for a constant $C'$ depending
only on $p$, $M$ and $t$.  Hence
$\#\mathrm{BipCol}(p)\preccurlyeq_{\rm lin}\#\mathrm{BipCol}(p+1)$.
\end{proof}

\subsection{Reducing the degree}\label{sub:overview-compress}

Finally, we explain the idea of \cref{prop:overview-compress}.
For clarity, we describe the case of colorings, that is, the reduction
to $\#\mathrm{BipCol}(q,q+1)$. \Cref{sec:compression} proves the general
case.

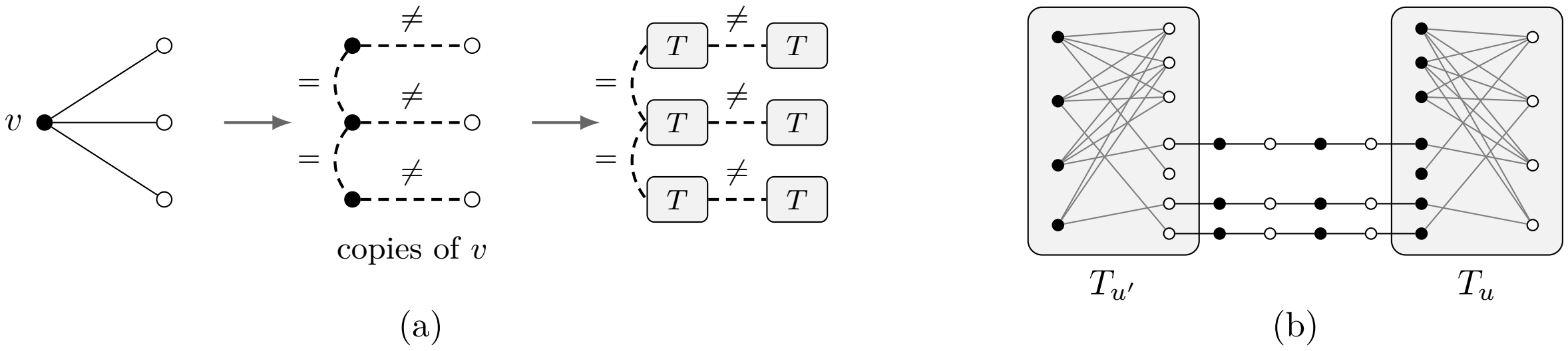
\begin{figure}[ht]
\centering
\begin{tikzpicture}[scale=0.85,
  lv/.style={circle,draw,fill=black,inner sep=1.5pt},
  rv/.style={circle,draw,fill=white,inner sep=1.5pt},
  sl/.style={circle,draw,fill=black,inner sep=1.1pt},
  sr/.style={circle,draw,fill=white,inner sep=1.1pt},
  eqc/.style={densely dashed,thick},
  tbox/.style={draw,rounded corners=2pt,fill=gray!10,minimum width=0.6cm,
               minimum height=0.45cm,inner sep=0pt,font=\scriptsize},
  every node/.style={font=\small}]
  \node[lv,label=left:$v$] (v) at (0,0) {};
  \foreach \k/\y in {1/0.9,2/0,3/-0.9}{\node[rv] (u\k) at (1.4,\y) {}; \draw (v)--(u\k);}
  \draw[-{Latex[length=2mm]},thick,black!60] (2.1,0)--(2.9,0);
  \foreach \k/\y in {1/0.9,2/0,3/-0.9}{
    \node[lv] (c\k) at (3.6,\y) {};
    \node[rv] (w\k) at (5.0,\y) {};
    \draw[eqc] (c\k)--node[above,font=\scriptsize]{$\ne$}(w\k);}
  \draw[eqc] (c1) to[bend right=40] node[left,font=\scriptsize]{$=$} (c2);
  \draw[eqc] (c2) to[bend right=40] node[left,font=\scriptsize]{$=$} (c3);
  \node[font=\footnotesize] at (4.3,-1.5) {copies of $v$};
  \draw[-{Latex[length=2mm]},thick,black!60] (5.7,0)--(6.5,0);
  \foreach \k/\y in {1/0.9,2/0,3/-0.9}{
    \node[tbox] (L\k) at (7.4,\y) {$T$};
    \node[tbox] (R\k) at (8.8,\y) {$T$};
    \draw[eqc] (L\k)--node[above,font=\scriptsize]{$\ne$}(R\k);}
  \draw[eqc] (L1.west) to[bend right=40] node[left,font=\scriptsize]{$=$} (L2.west);
  \draw[eqc] (L2.west) to[bend right=40] node[left,font=\scriptsize]{$=$} (L3.west);
  \node at (4.4,-2.4) {(a)};
  \begin{scope}[xshift=11.5cm]
  \draw[rounded corners=4pt,fill=gray!10] (0,-1.55) rectangle (2.0,1.35);
  \node at (1.0,-1.9) {$T_{u'}$};
  \foreach \k/\y in {1/1.1,2/0.7,3/0.3}{\node[sr] (bb\k) at (1.65,\y) {};}
  \foreach \k/\y in {1/-0.25,2/-0.6,3/-0.95,4/-1.3}{\node[sr] (Q\k) at (1.65,\y) {};}
  \foreach \k/\y in {1/1.0,2/0.25,3/-0.5,4/-1.2}{\node[sl] (ww\k) at (0.35,\y) {};}
  \draw[rounded corners=4pt,fill=gray!10] (4.25,-1.55) rectangle (6.25,1.35);
  \node at (5.25,-1.9) {$T_u$};
  \foreach \k/\y in {1/1.1,2/0.7,3/0.3}{\node[sl] (B\k) at (4.6,\y) {};}
  \foreach \k/\y in {1/-0.25,2/-0.6,3/-0.95,4/-1.3}{\node[sl] (P\k) at (4.6,\y) {};}
  \foreach \k/\y in {1/1.0,2/0.25,3/-0.5,4/-1.2}{\node[sr] (W\k) at (5.9,\y) {};}
  \foreach \a/\b in {1/1,1/2,1/3,1/4,2/1,2/2,2/3,2/4,3/1,3/2,3/3}{
    \draw[gray] (B\a)--(W\b); \draw[gray] (bb\a)--(ww\b);}
  \foreach \a/\b in {1/3,2/1,3/4,4/2}{
    \draw[gray] (P\a)--(W\b); \draw[gray] (Q\a)--(ww\b);}
  \foreach \k/\y in {1/-0.25,3/-0.95,4/-1.3}{
    \node[sl] (n\k) at (2.24,\y) {};
    \node[sr] (o\k) at (2.83,\y) {};
    \node[sl] (r\k) at (3.42,\y) {};
    \node[sr] (p\k) at (4.01,\y) {};
    \draw (Q\k)--(n\k)--(o\k)--(r\k)--(p\k)--(P\k);}
  \node at (3.125,-2.4) {(b)};
  \end{scope}
\end{tikzpicture}
\caption{(a)~A vertex $v$ of degree three is split into three copies,
and every copy is then replaced by a copy of $T$.  Dashed lines are
constraints.  (b)~Two copies $T_{u'}$ and $T_u$ of $T$ joined by $K$
paths of length $\ell$ between ports, for an inequality constraint,
drawn here with $K=3$ and $\ell=5$.}
\label{fig:overview-compress}
\end{figure}

\paragraph{Splitting vertices on both sides.}
We start from an instance $H$ of $\#\mathrm{BipCol}(q)$, a bipartite
graph with no bound on its degrees.  We split the vertices of $H$ as in
\cref{sub:overview-lift}, but now on both sides, so every edge
$e=\{v,v'\}$ of $H$ becomes an edge $\{v_e,v'_e\}$ between copies.  Let
$\widetilde H$ be the graph obtained by also joining every two
consecutive copies of the same vertex by an edge.  Its edges are
constraints between the colors of the copies.  An edge between
consecutive copies is an \emph{equality} constraint, which requires the
colors of its ends to be equal, and an edge $\{v_e,v'_e\}$ is an
\emph{inequality} constraint, which requires them to be different.  We
write $E_=(\widetilde H)$ and $E_{\ne}(\widetilde H)$ for the sets of
equality and inequality constraints.  See \cref{fig:overview-compress}(a).

Every copy lies in at most three
constraints.  The number of colorings of the copies that satisfy all
constraints is exactly $Z_q(H)$.  Next, we replace every copy by a
gadget with many ports, and realize every constraint by many long
paths between ports of two gadgets.

\paragraph{A gadget with $q$ phases.}
The gadget $T$ is a bipartite graph of maximum degree $q+1$, and we
call its left vertices of degree one \emph{ports}.  We obtain it from a
random bipartite graph $Q$.  Let $w\in(0,1)$ be a constant depending
only on $q$, given in \cref{sub:leaf-bulk}, and let $N$ be a large
integer such that the following numbers are integers.  The graph $Q$
has $N/(q+1)$ right vertices of degree $q+1$, and its left side
consists of $wN/(q+1)$ vertices of degree $q+1$ and $(1-w)N$ ports.
Thus both sides have $N$ half-edges, and we pair them by a uniformly
random perfect matching.  The graph $Q$ may have parallel edges, and
$T$ is a suitable realization of $Q$ with its parallel edges deleted.
See \cref{fig:overview-compress}(b).  

For a proper $q$-coloring of
$T$, let $f=(f_1,\ldots,f_q)$ be the color frequency vector of
its ports, where $f_j$ is the fraction of ports of color $j$.  For
$i\in[q]$, define the probability vector
\begin{align*}
 \pi_i=\lambda e_i+(1-\lambda)\Bigl(\frac1q,\ldots,\frac1q\Bigr),
\end{align*}
where $e_i$ is the $i$th standard basis vector and $\lambda\in(0,1)$ is
a constant depending only on $q$, given in \cref{sub:leaf-bulk}.  Thus
$\pi_i$ gives color $i$ a higher frequency, and all other colors a
common lower frequency.  A first-moment calculation shows that, for a specific $w$, the colorings of
the random graph with $f$ far from all of $\pi_1,\ldots,\pi_q$ make up
only a small fraction of its expected number of colorings.  The following lemma states the resulting
property of $T$ rigorously.  It is the case of colorings of
\cref{prop:leaf-gadget}, which is proved in \cref{sub:leaf-bulk}.

\begin{lemma}\label{lem:leaf-gadget}
For every $\eps\in(0,\lambda)$, $\delta>0$ and integer $N_0\ge1$, there
is a graph $T$ as above with at least $N_0$ ports such that the
following holds.  For $i\in[q]$, let $\Omega_i$ be the set of proper
$q$-colorings of $T$ with $\norm{f-\pi_i}_1<\eps$.  Then the sets
$\Omega_1,\ldots,\Omega_q$ are disjoint, have equal size, and
satisfy $\abs{\Omega_1\cup\cdots\cup\Omega_q}\ge(1-\delta)Z_q(T)$.
\end{lemma}

We call $i$ the \emph{phase} of a coloring in $\Omega_i$.  By
\cref{lem:leaf-gadget}, a copy of $T$ behaves like a single vertex whose
color is its phase.

\begin{remark}\label{remark:first-moment}
\Cref{lem:leaf-gadget} concerns only the color frequency vector $f$ of
the ports.  We only need one realization of the random graph on which $\abs{\Omega_1\cup\cdots\cup\Omega_q}\ge(1-\delta)Z_q(T)$.  So
it suffices to show $\E\abs{\Omega_1\cup\cdots\cup\Omega_q}\ge(1-\delta)\E Z_q(Q)$, where the expectation is taken over the random graph. This needs only a first-moment calculation.

This differs from~\cite{GSV:colorings}.  There, copies of the gadget
are joined by edges between their ports, and to compute the
effect of these edges, they need a gadget with the colors of the ports being nearly independent given the phase. They prove this by a
second-moment argument.

We avoid this requirement by wiring the gadgets randomly, which places
the independence in the choice of the ports rather than in their
colors.  As described below, we join two gadgets by paths whose
endpoints are chosen independently and uniformly at random.  For fixed colorings of the two gadgets whose
ports have color frequency vectors $f$ and $f'$, the weight that the
paths give to these colorings depends only on the number of paths
whose two ends have equal colors, which is a binomial random
variable with success probability $f\cdot f'$.  So the only
concentration we need is that of a binomial random variable, which
avoids a second-moment analysis of the random gadget.  The
probabilistic method then gives a fixed choice of endpoints that works
for all constraints on average over the colorings.
\end{remark}

\paragraph{Paths between gadgets.}
We replace each copy $u$ of a vertex of $H$ by its own copy $T_u$ of
$T$, with the two sides of $T$ exchanged if $u$ lies on the right, so
that the ports of $T_u$ lie on the same side as $u$.  We now explain
how to join the ports of $T_u$ and $T_{u'}$ to approximately realize
the constraint between two copies $u$ and $u'$.  For this, we connect
$T_u$ and $T_{u'}$ by $K$ paths of length $\ell$ between distinct
ports, with new interior vertices, where $K$ and $\ell$ are chosen
separately for equalities and inequalities. Every port is used by at most one
path, so the maximum degree stays $q+1$.  See
\cref{fig:overview-compress}(b).

Fix colorings of $T_u$ and $T_{u'}$ with phases $i$ and $j$.  If we pick
a port of $T_u$ and a port of $T_{u'}$ independently and uniformly at
random, their colors are equal with probability close to
\begin{align*}
 \pi_i\cdot\pi_j=\frac{1-\lambda^2}q+\lambda^2\one\{i=j\},
\end{align*}
which is larger when $i=j$.  A path favors equal colors at its ends if
its length is even and different colors if its length is odd.  An
equality constraint joins two copies on the same side and an inequality
constraint joins two copies on opposite sides, so bipartiteness forces
even paths for equalities and odd paths for inequalities.  Hence if
the gadgets are wired randomly, that is, every path has independent
uniformly random endpoints, the paths reward
equal phases for an equality and penalize them for an inequality.  The
following lemma quantifies this, where we put $\varsigma=+1$ for an equality
and $\varsigma=-1$ for an inequality.  It is the case of colorings of
\cref{lem:random-endpoints}, which is proved in \cref{sub:weak-paths}.

\begin{lemma}\label{lem:weak-paths}
Let $\gamma_0,\vartheta>0$.  There is $\eps\in(0,\lambda)$, and for each
$\varsigma\in\{+1,-1\}$ there are integers $\ell_\varsigma,K_\varsigma\ge1$
with $(-1)^{\ell_\varsigma}=\varsigma$ and a constant $c_\varsigma>0$, such
that the following holds for every graph $T$ given by
\cref{lem:leaf-gadget} with this $\eps$.  Join two copies of $T$ by
$K_\varsigma$ paths of length $\ell_\varsigma$, whose endpoints are independent
uniformly random ports of the respective copies.  For proper colorings
$\sigma$ and $\sigma'$ of the two copies with phases $i$ and $j$, the
number $Z(\sigma,\sigma')$ of proper colorings of the interiors of the
paths satisfies
\begin{align*}
 \E\bigl|c_\varsigma Z(\sigma,\sigma')-\e^{\varsigma\gamma_0\one\{i=j\}}\bigr|\le\vartheta,
\end{align*}
where the expectation is over the endpoints.
\end{lemma}

\Cref{lem:weak-paths} is for random endpoints, whereas the graph must
be fixed.  We average its bound also over the colorings of the
gadgets, and the probabilistic method then gives a fixed choice of
distinct endpoints for all constraints that keeps the total error
linear in the size of $H$, as required for a linear reduction (see
\cref{sub:weak-paths}).

For $\#\mathrm{Potts}(q,B,\Delta)$ in \cref{thm:potts}, a similar
construction works.  An edge is then no longer a hard constraint, but
it is still antiferromagnetic, so paths still favor or disfavor
equal colors at their ends according to their parity.

\section{Hardness for three colors}
\label{sec:ternary}

In this section we prove \cref{lem:block-interaction} and then
\cref{prop:overview-ternary}, using the construction of
\cref{sub:overview-ternary}.

\subsection{Proof of \texorpdfstring{\cref{lem:block-interaction}}{the interaction lemma}}
\label{sub:ternary-connector}

\begin{proof}[Proof of \cref{lem:block-interaction}]
As in \cref{sub:overview-ternary}, we only consider colorings with
$\sigma(u_L)=1$ and $\sigma(u_R)=2$.  Recall that then, in state $0$ of
a block, its right terminals have color $2$
and its left terminals are colored from $\{1,3\}$.  In state $1$, its
left terminals have color $1$ and its right terminals are colored from
$\{2,3\}$.  Consider one connector, joining $x\in R_v$ to $y\in L_{v'}$.
For $k,l\in\{0,1\}$, let $P_{kl}$ be the number of proper colorings of
the connector in which $x$ has a color allowed by state $k$ and $y$ has
a color allowed by state $l$.  We first compute $P$.

Order the colors as $1,2,3$, let $W_3$ be the $3\times3$
matrix with zero diagonal and all other entries $1$, which is the
compatibility matrix of one edge, and let $D_R=\diag(1,2,1)$ and
$D_L=\diag(2,1,1)$.  A leaf of a right vertex $a_i$ is adjacent to
$a_i$ and to $u_R$, so it has $3-\abs{\{\sigma(a_i),2\}}$ available
colors, which is the diagonal entry of $D_R$ at $\sigma(a_i)$.
Similarly, a leaf of a left vertex gives $D_L$.  The vertices
$a_2,a_4,a_5,a_7$ divide the path into segments of lengths
$2,2,1,2,2$.  Reading the path from $x$ to $y$ and summing over the
colors of $a_1,\ldots,a_8$ and of the leaves, the number of colorings with $\sigma(x)=i$ and $\sigma(y)=j$
is the $(i,j)$ entry of
\begin{align*}
 U=W_3^2D_RW_3^2D_R^2W_3D_L^2W_3^2D_LW_3^2
 =\begin{pmatrix}
 1696&1253&1275\\
 2307&1696&1729\\
 1729&1275&1296
 \end{pmatrix}.
\end{align*}
Summing $U$ over the allowed colors of $x$ and $y$ gives
\begin{align*}
 P=\begin{pmatrix}
 U_{21}+U_{23}&U_{21}\\
 U_{21}+U_{23}+U_{31}+U_{33}&U_{21}+U_{31}
 \end{pmatrix}
 =\begin{pmatrix}4036&2307\\7061&4036\end{pmatrix},
\end{align*}
so $P_{00}=P_{11}=4036$ and $P_{01}P_{10}=2307\cdot7061=4036^2+431$.

Now let $k$ and $l$ be the states at $v$ and $v'$.  The connector from
$R_v$ to $L_{v'}$ has $P_{kl}$ colorings, and the connector from $R_{v'}$ to
$L_v$ has $P_{lk}$ colorings.  The two connectors share only the
reference vertices, whose colors are fixed, so the number of colorings
of both is $P_{kl}P_{lk}$.  If $k=l$, this is $Z_==P_{kk}^2=4036^2$.
Otherwise it is $Z_{\ne}=P_{01}P_{10}=4036^2+431$.  Hence
$Z_{\ne}/Z_==\theta$ with $\theta=1+431/4036^2>1$.
\end{proof}

\subsection{Proof of \texorpdfstring{\cref{prop:overview-ternary}}{the proposition}}
\label{sub:ternary-count}

Recall that $F$ is an instance of MAX-CUT, a graph of maximum degree at
most three with $n$ vertices, $m$ edges and no isolated vertices, and
that $H_3(F)$ has a
block for every vertex of $F$ and $h$ pairs of connectors for every
edge of $F$.  The following claim shows that $Z_3(H_3(F))$ determines
$\theta^{h\MaxCut(F)}$ up to a known factor and a factor $2^{\pm n}$.

\begin{claim}\label{cl:ternary-window}
For every graph $F$ of maximum degree at most three, with $n$ vertices,
$m$ edges and no isolated vertices, and every integer $h\ge1$,
\begin{align*}
 2^{-n}\,6\cdot Z_=^{hm}\theta^{h\MaxCut(F)}
 \le Z_3(H_3(F))
 \le2^n\,6\cdot Z_=^{hm}\theta^{h\MaxCut(F)}.
\end{align*}
\end{claim}

\begin{proof}
By the symmetry of the colors, $Z_3(H_3(F))=6Z$, where $Z$ is the
number of proper colorings with $\sigma(u_L)=1$ and $\sigma(u_R)=2$.
For $S\subseteq V(F)$, let $Z_S$ be the number of these colorings
that are in state $1$ at every vertex of $S$ and in state $0$ at every
other vertex of $F$.
Every coloring is in at least one and at most two states at each $v$,
so
\begin{align*}
 Z\le\sum_{S}Z_S\le2^nZ.
\end{align*}

Fix $S$, and restrict every terminal to the colors allowed by the
state of its block.  Every such choice is proper on all edges of the
blocks, including the edges to the reference vertices.  So the only
remaining constraints are in the connectors.  Since every terminal
belongs to exactly one connector, $Z_S$ is the product, over the edges $\{v,v'\}$ of
$F$, of the numbers of colorings of the $h$ pairs of connectors between
$v$ and $v'$.  By \cref{lem:block-interaction},
$Z_S=Z_=^{hm}\theta^{h\cut_F(S)}$, where $\cut_F(S)$ is the
number of edges of $F$ with exactly one endpoint in $S$.  The sum of
$\theta^{h\cut_F(S)}$ over the $2^n$ sets $S$ lies between
$\theta^{h\MaxCut(F)}$ and $2^n\theta^{h\MaxCut(F)}$.  Combining these
bounds proves the claim.
\end{proof}

\begin{proof}[Proof of \cref{prop:overview-ternary}]
Choose an integer $h\ge1$ such that $\delta=hg\log\theta-2\log2>0$,
put $\Gamma=9h^2+117h+3$ and $\eps=\delta/(4\Gamma)$, and fix a
rational number $\rho$ with $\e^{\delta/4}<\rho<\e^{3\delta/4}$.
Suppose that an algorithm, given an instance $H$ of
$\#\mathrm{BipCol}(3)$, outputs $\widehat Z=\e^{\pm\eps s(H)}Z_3(H)$.

Let $(F,\kappa)$ be an instance of gap MAX-CUT.  If $F$ has no edges,
then $\MaxCut(F)=0$ and the answer is immediate.  Otherwise, removing
the isolated vertices of $F$ preserves the promise, since it does not
change $\MaxCut(F)$ and does not increase $\abs{V(F)}$.  So we may
assume that $F$ has at least one edge and no isolated vertices, and put
$n=\abs{V(F)}$ and $m=\abs{E(F)}$.  If $\kappa<0$ or $\kappa\ge m$, then at
most one of the two alternatives of \cref{thm:gap-maxcut} is possible,
and the answer is immediate.  So assume $0\le\kappa<m$, and
construct $H_3(F)$ in polynomial time.  It is a simple bipartite graph,
since distinct connectors share only the reference vertices.  Its
blocks have $4hm$ vertices and at most $6h^2m+4hm$ edges, since
$\abs{L_v}=\abs{R_v}\le3h$, and its $2hm$ connectors have $14$ new
vertices and $21$ edges each.  Since $m\le3n/2$,
\begin{align*}
 s(H_3(F))\le3+6h^2m+78hm\le\Gamma n.
\end{align*}
The algorithm, run on $H_3(F)$, therefore outputs
$\widehat Z=\e^{\pm\delta n/4}Z_3(H_3(F))$.

Put $Z^*=6\cdot Z_=^{hm}\rho^n2^n\theta^{h\kappa}$.  If
$\MaxCut(F)\le\kappa$, then by \cref{cl:ternary-window}
\begin{align*}
 \widehat Z\le\e^{\delta n/4}2^n\,6\cdot Z_=^{hm}\theta^{h\kappa}<Z^*.
\end{align*}
If $\MaxCut(F)\ge\kappa+gn$, then, since $\theta^{hgn}=4^n\e^{\delta n}$,
\begin{align*}
 \widehat Z\ge\e^{-\delta n/4}2^{-n}\,6\cdot Z_=^{hm}\theta^{h(\kappa+gn)}
 =\e^{3\delta n/4}2^n\,6\cdot Z_=^{hm}\theta^{h\kappa}>Z^*.
\end{align*}
The number $Z^*$ is rational, since $\theta$ and $\rho$ are, and it can be
computed in time polynomial in $n$, because $\kappa<m\le3n/2$.  Comparing
$\widehat Z$ with $Z^*$ therefore decides the instance in polynomial
time.
\end{proof}

\section{Increasing the number of colors}
\label{sec:alphabet}

In this section we prove \cref{lem:lift-gadget,lem:split}, using the
constructions of
\cref{sub:overview-lift}.  In \cref{sub:kempe} we bound how much the number of
colorings changes when the requirement that two vertices have equal or
different colors is replaced by a weight that only penalizes its
violation.  We prove
\cref{lem:lift-gadget} in \cref{sub:lift-gadget} and \cref{lem:split}
in \cref{sub:lift-proof}.  Throughout,
$p\ge3$ is fixed, and constants may depend on $p$ and on the fixed
accuracy parameters, but not on the input.

\subsection{Cost of softening}\label{sub:kempe}

Let $V$ be a finite set of vertices, each assigned to the left or the
right side, and let $\mathcal E$ be a finite family of pairs of distinct
vertices of $V$, which we call \emph{constraints}.  A constraint
$e=\{u,v\}$ in $\mathcal E$ requires $\sigma(u)\ne\sigma(v)$ if $u$ and $v$
lie on opposite sides, and $\sigma(u)=\sigma(v)$ if they lie on the same
side.  Let $\chi_e(\sigma)$ be the indicator that $\sigma$ satisfies $e$.
We also \emph{soften} constraints, so that a violation is not forbidden
but only receives a weight $\omega_e\in[0,1]$.  That is, we put
\begin{align}\label{eq:soft-factor}
 \phi_e(\sigma)=\omega_e+(1-\omega_e)\chi_e(\sigma)
 =\begin{cases}1,&e\text{ satisfied},\\ \omega_e,&e\text{ violated}.\end{cases}
\end{align}
Thus $\omega_e=0$ gives the hard constraint and $\omega_e=1$ removes it.
For two vertices $x\ne y$ in $V$, write
\begin{align*}
 Z^{\rm eq}=\sum_{\sigma:\,\sigma(x)=\sigma(y)}\prod_{e\in\mathcal E}\phi_e(\sigma),
 \qquad
 Z^{\rm ne}=\sum_{\sigma:\,\sigma(x)\ne\sigma(y)}\prod_{e\in\mathcal E}\phi_e(\sigma),
\end{align*}
where $\sigma$ ranges over the maps $V\to[p]$.

The following lemma adds one more constraint between $x$ and $y$ to
$\mathcal E$.  If $x$ and $y$ lie on opposite sides, the weighted count
becomes $Z^{\rm ne}$ for the hard constraint and
$Z^{\rm ne}+\omega Z^{\rm eq}$ for the constraint softened with weight
$\omega$, and similarly if they lie on the same side.  The lemma shows that, for small $\omega$, the
weighted count is almost the same whether this constraint is hard or
softened with weight $\omega$.  It is a consequence of a correlation
inequality of Ferreira and Sokal~\cite{FerreiraSokal1999} for Potts
antiferromagnets on bipartite graphs.

\begin{lemma}[Cost of softening]\label{cor:softening}
Let $\mathcal E$, $x$ and $y$ be as above, and let $\omega\in[0,1]$.
\begin{enumerate}[label=(\roman*)]
\item If $x,y$ lie on opposite sides, then
\begin{align}\label{eq:soft-inequality-cost}
 Z^{\rm ne}\le Z^{\rm ne}+\omega Z^{\rm eq}
 \le\Bigl(1+\frac{\omega}{p-1}\Bigr)Z^{\rm ne}.
\end{align}
\item If $x,y$ lie on the same side, then
\begin{align}\label{eq:soft-equality-cost}
 Z^{\rm eq}\le Z^{\rm eq}+\omega Z^{\rm ne}
 \le\bigl(1+(p-1)\omega\bigr)Z^{\rm eq}.
\end{align}
\end{enumerate}
\end{lemma}

\begin{proof}
The left inequalities are clear.  So it suffices to show that $Z^{\rm eq}\le Z^{\rm ne}/(p-1)$
in case (i) and $Z^{\rm ne}\le(p-1)Z^{\rm eq}$ in case (ii).

Suppose first that $\omega_e>0$ for every $e\in\mathcal E$, and put
$\gamma_e=\log(1/\omega_e)\ge0$.  For a constraint $e=\{u,v\}$, the
factor $\phi_e$ is proportional to $\exp(\gamma_e\one\{\sigma(u)=\sigma(v)\})$
if $u$ and $v$ lie on the same side, and to
$\exp(-\gamma_e\one\{\sigma(u)=\sigma(v)\})$ if they lie on opposite
sides.  So the measure $\mu$ on maps
$\sigma:V\to[p]$ proportional to $\prod_{e\in\mathcal E}\phi_e(\sigma)$ is
also proportional to
\begin{align*}
 \exp\Bigl(\sum_{\{u,v\}}\gamma_{uv}\one\{\sigma(u)=\sigma(v)\}\Bigr),
\end{align*}
where the sum is over pairs of distinct vertices, and $\gamma_{uv}$ is
the sum of $\gamma_e$ over the constraints joining $u$ and $v$ if $u$
and $v$ lie on the same side, and minus this sum if they lie on
opposite sides.  Hence $\gamma_{uv}\ge0$ if $u$ and $v$ lie on the same side, and
$\gamma_{uv}\le0$ if they lie on opposite sides.  For Potts models of
this form with these sign conditions, Ferreira and Sokal
\cite[Appendix~A, Example~2, Eqs.~(A.11) and (A.15)]{FerreiraSokal1999}
show that two distinct vertices have equal colors with probability at
least $1/p$ if they lie on the same side, and with probability at most
$1/p$ if they lie on opposite sides.  Under $\mu$, the event
$\sigma(x)=\sigma(y)$ has probability $Z^{\rm eq}/(Z^{\rm eq}+Z^{\rm ne})$.
So this probability is at most $1/p$ in case (i) and at least $1/p$ in
case (ii).  Clearing denominators gives $(p-1)Z^{\rm eq}\le Z^{\rm ne}$ in
case (i) and $Z^{\rm ne}\le(p-1)Z^{\rm eq}$ in case (ii).

Both $Z^{\rm eq}$ and $Z^{\rm ne}$ are polynomials in the parameters
$\omega_e$.  So these two inequalities extend by continuity to the case
where some $\omega_e$ are $0$.

\end{proof}

\subsection{Proof of \texorpdfstring{\cref{lem:lift-gadget}}{the lifting lemma}}
\label{sub:lift-gadget}

We first count the colorings of one gadget.  Recall that, once the
color of $u$ is fixed, the other $p$ colors are called active.  For
integers $a\ge b\ge1$, let $\onto(a,b)$ be the number of surjections
from a set of size $a$ onto a set of size $b$.

\begin{lemma}\label{lem:gadget-count}
Fix integers $D_0,t\ge1$ and $\eps>0$.  For every large enough $M$,
the following holds with $C_M=\onto((p-1)M,p-1)\,2^{2M}$.  Let $y\in V_R(H)$ have neighbors $x_1,\ldots,x_k$
in $H$, where $k\le D_0$, and fix the color of $u$ and active colors of
$x_1,\ldots,x_k$.  For an active color $j$, let $k_j$ be the number of
$i$ with $\sigma(x_i)=j$, and let $Z_y$ be the number of colorings of
the gadget of $y$ that are proper together with these fixed colors.
Then
\begin{align*}
 C_M\sum_j2^{-tk_j}\le Z_y\le\e^{\eps}C_M\sum_j2^{-tk_j},
\end{align*}
where $j$ ranges over the active colors.
\end{lemma}

\begin{proof}
The vertices of $L_y$ are
adjacent to $u$, so they use only active colors.  We call a coloring of
the gadget \emph{good} if $L_y$ uses exactly $p-1$ active colors.

Fix an active color $j$, and count the good
colorings in which $j$ is the active color omitted by $L_y$.  There are
$\onto((p-1)M,p-1)$ colorings of $L_y$ onto the other $p-1$ active
colors.  Every vertex of $R_y$ is adjacent to all of $L_y$ but not to $u$, so
it can use exactly the colors $j$ and $\sigma(u)$.  A vertex of $R_y$
joined to $x_i$ keeps both colors if $\sigma(x_i)\ne j$, and only the
color $\sigma(u)$ if $\sigma(x_i)=j$.  Since different edges use different
vertices of $R_y$, the number of these colorings is $C_M2^{-tk_j}$.
Summing over $j$, the number of good colorings is
$C_M\sum_j2^{-tk_j}$.  This proves the lower bound, and also shows that
the number of good colorings is at least $C_M2^{-tD_0}$.

It remains to bound the colorings that are not good.  Suppose that
$L_y$ uses exactly $r\ne p-1$
active colors, so $1\le r\le p$.  For each of the $\binom pr$ choices
of these colors, $L_y$ has at most $r^{(p-1)M}$ colorings.  Every vertex
of $R_y$ is adjacent to all of $L_y$, so it has at most $p+1-r$ colors,
even without its edges to the vertices $x_i$.  Since $\abs{R_y}=2M$,
the number of colorings that are not good is at most
\begin{align*}
 \sum_{r\ne p-1}\binom pr\,r^{(p-1)M}(p+1-r)^{2M}
 =\sum_{r\ne p-1}\binom pr\,\e^{M\phi(r)},
\end{align*}
where $\phi(z)=(p-1)\log z+2\log(p+1-z)$.
The function $\phi$ is strictly concave on $(0,p+1)$, and
$\phi'(z)=(p-1)/z-2/(p+1-z)$ vanishes at $z=p-1$.  So $\phi$ has its
maximum at $z=p-1$, where $\e^{\phi(p-1)}=(p-1)^{p-1}4$.  Let
$c_1=\min\{\phi(p-1)-\phi(r):r\in\{1,\ldots,p\}\setminus\{p-1\}\}>0$.
Then $\e^{M\phi(r)}\le\e^{-c_1M}\bigl((p-1)^{p-1}4\bigr)^M$ for every
$r\ne p-1$, and since $\sum_r\binom pr\le2^p$, the number of colorings
that are not good is at most
\begin{align*}
 2^p\e^{-c_1M}\bigl((p-1)^{p-1}4\bigr)^M.
\end{align*}
Subtracting the maps that miss one of the $p-1$ colors gives
$\onto((p-1)M,p-1)\ge(p-1)^{(p-1)M}-(p-1)(p-2)^{(p-1)M}$, so
$C_M\ge\frac12\bigl((p-1)^{p-1}4\bigr)^M$ for all large $M$.  Hence the
number of colorings that are not good is at most
$2^{p+1}\e^{-c_1M}C_M$.  Since the number of good colorings is at least
$C_M2^{-tD_0}$, this is at most $2^{p+1+tD_0}\e^{-c_1M}$ times the number
of good colorings, and
\begin{align*}
 Z_y\le\bigl(1+2^{p+1+tD_0}\e^{-c_1M}\bigr)C_M\sum_j2^{-tk_j},
\end{align*}
and the upper bound holds once $M$ is so large that
$\log(1+2^{p+1+tD_0}\e^{-c_1M})\le\eps$.
\end{proof}

The gadgets realize every edge of $H$ only as a soft constraint, which
contributes a factor $2^{-t}$ when its ends have the same color.  So
the count we obtain is $Z_{p,2^{-t}}(H)$, with $Z_{p,B}$ defined as
in \cref{sec:introduction} with $p$ colors in place of $q$.  The
following claim shows that this softening changes the count only
slightly.  Every edge of $H$ joins vertices on opposite sides, so it
follows by softening the edges one at a time by
\cref{cor:softening}(i).

\begin{claim}\label{cl:soft-coloring}
For every bipartite graph $H$ and every $B\in[0,1)$,
\begin{align*}
 Z_p(H)\le Z_{p,B}(H)
 \le\Bigl(1+\frac{B}{p-1}\Bigr)^{\abs{E(H)}}Z_p(H).
\end{align*}
\end{claim}

\begin{proof}[Proof of \cref{lem:lift-gadget}]
Choose $t$ with $\log(1+2^{-t}/(p-1))\le\eps/2$, and then $M$ with
$2M\ge tD_0$ so that \cref{lem:gadget-count} holds with $\eps/2$ in
place of $\eps$.  Fix the color $\sigma(u)$ of $u$ and the colors of the
vertices of $V_L(H)$, which are active.  The gadgets of different
vertices of $V_R(H)$ share no vertices, so the number of colorings of
$J$ with these fixed colors is the product of the numbers $Z_y$ over
$y\in V_R(H)$.  By \cref{lem:gadget-count}, this product is
$\e^{\pm(\eps/2)\abs{V_R(H)}}C_M^{\abs{V_R(H)}}\prod_y\sum_j2^{-tk_j(y)}$, where
$k_j(y)$ is the number $k_j$ of \cref{lem:gadget-count} for $y$.  Identify
the active colors with $[p]$.  Summing
$\prod_y\sum_j2^{-tk_j(y)}$ over the colors of $V_L(H)$ gives
$Z_{p,2^{-t}}(H)$, where $j$ plays the role of
the color of $y$.  Summing over the $p+1$ choices of $\sigma(u)$,
\begin{align*}
 (p+1)C_M^{\abs{V_R(H)}}Z_{p,2^{-t}}(H)\le Z_{p+1}(J)
 \le\e^{(\eps/2)\abs{V_R(H)}}(p+1)C_M^{\abs{V_R(H)}}Z_{p,2^{-t}}(H),
\end{align*}
and \cref{cl:soft-coloring} with the choice of $t$ gives
the lemma, since $\abs{V_R(H)}+\abs{E(H)}\le s(H)$.
\end{proof}

\subsection{Proof of \texorpdfstring{\cref{lem:split}}{the splitting lemma}}
\label{sub:lift-proof}

\begin{proof}[Proof of \cref{lem:split}]
Put $\omega_b=((p-2)/(p-1))^b$, and choose $b$ with
$\log(1+(p-1)\omega_b)\le\eps$.  The right vertices of $\widehat H$ are
the copies.  Every copy is joined to at most one vertex of $V_L(H)$ and lies in
at most two bundles of $b$ paths, so its degree is at most $1+2b$.  Let
$k$ be the number of pairs of consecutive copies.  Then
\begin{align*}
 k=\sum_{y\in V_R(H)}\max\{\deg_H(y)-1,0\}\le\abs{E(H)}
\end{align*}
and $\abs{V_L(\widehat H)}-\abs{V_L(H)}=bk$.  Every non-isolated
$y\in V_R(H)$ has $\deg_H(y)$ copies, so
$\abs{V_R(\widehat H)}\le\abs{V_R(H)}+\abs{E(H)}$.  So $\widehat H$ has
at most $\abs{V(H)}+(1+b)\abs{E(H)}$ vertices and at most
$(1+2b)\abs{E(H)}$ edges, which gives
$s(\widehat H)\le\abs{V(H)}+(2+3b)\abs{E(H)}\le(2+3b)s(H)$.

Now replace each bundle of $b$ paths by the constraint that its two
ends, which both lie on the right side, have the same color.  The colorings satisfying these constraints
are obtained from the colorings of $H$ by giving all copies of every
$y\in V_R(H)$ the color of $y$, so their number is exactly $Z_p(H)$.  A
middle vertex of a path has $p-1$ available colors when the two ends of
its path have equal colors and $p-2$ otherwise.  So a bundle between
two consecutive copies $y_1$ and $y_2$ contributes
\begin{align*}
 (p-1)^b\bigl(\one\{\sigma(y_1)=\sigma(y_2)\}
 +\omega_b\one\{\sigma(y_1)\ne\sigma(y_2)\}\bigr).
\end{align*}
Softening the $k$ constraints one at a time by
\cref{cor:softening}(ii) gives
\begin{align*}
 (p-1)^{bk}Z_p(H)
 \le Z_p(\widehat H)
 \le(p-1)^{bk}\bigl(1+(p-1)\omega_b\bigr)^kZ_p(H)
 \le\e^{\eps\abs{E(H)}}(p-1)^{bk}Z_p(H).
\end{align*}
This proves the lemma, since $bk=\abs{V_L(\widehat H)}-\abs{V_L(H)}$ and
$\abs{E(H)}\le s(H)$.
\end{proof}

\section{Reducing the degree}
\label{sec:compression}

In this section we prove \cref{prop:overview-compress}.  Fix an integer
$q\ge3$, a real number $B\in[0,1)$, and an integer $\Delta$ with
$\Delta(1-B)>q$.  We split the vertices of the input graph and
soften the resulting constraints in \cref{sub:signed-clones}, construct
the gadget in \cref{sub:leaf-criterion,sub:leaf-bulk}, and join gadgets
by paths to complete the reduction in
\cref{sub:weak-paths,sub:compression-completion}.

\subsection{Splitting vertices and softening the constraints}
\label{sub:signed-clones}

Let $H$ be a bipartite graph, and let $\widetilde H$ be the graph of
\cref{sub:overview-compress}, whose vertices are the copies of the
vertices of $H$.  Recall that the edges of $E_=(\widetilde H)$ and
$E_{\ne}(\widetilde H)$ are the equality and inequality constraints,
respectively.  A vertex of degree $k\ge1$ has $k$ copies, so
$\abs{V(\widetilde H)}\le\abs{V(H)}+2\abs{E(H)}$.  Since
$\abs{E_{\ne}(\widetilde H)}=\abs{E(H)}$ and
$\abs{E_=(\widetilde H)}\le2\abs{E(H)}$, there are
$\abs{E(\widetilde H)}\le3\abs{E(H)}$ constraints.  Two copies are joined by at most one
constraint.  With all constraints hard,
the number of assignments $V(\widetilde H)\to[q]$ satisfying all
constraints is exactly $Z_q(H)$.

Fix a strength $\gamma_0>0$.  For colors $i,j\in[q]$ define the soft
equality and inequality
\begin{align}\label{eq:soft-signed-interactions}
 \psi_+(i,j)&=\begin{cases}1,&i=j,\\ \e^{-\gamma_0},&i\ne j,
              \end{cases}&
 \psi_-(i,j)&=\begin{cases}\e^{-\gamma_0},&i=j,\\ 1,&i\ne j,
              \end{cases}
\end{align}
and let
$Z_{\rm soft}=\sum_{\sigma:V(\widetilde H)\to[q]}\prod_{e\in E(\widetilde H)}\psi_{\varsigma(e)}(\sigma(x_e),\sigma(y_e))$,
where $e=\{x_e,y_e\}$, and
$\varsigma(e)$ is $+1$ if $e$ is an equality and $-1$ if $e$ is an
inequality, with $\psi_{+1}=\psi_+$ and $\psi_{-1}=\psi_-$.

\begin{lemma}[Softening the constraints]\label{lem:signed-softening}
For every $\delta>0$ there is $\gamma_0=\gamma_0(q,\delta)$ such that
\begin{align}\label{eq:signed-softening-result}
 Z_q(H)\le Z_{\rm soft}\le\e^{\delta\abs{E(H)}}Z_q(H).
\end{align}
\end{lemma}

\begin{proof}
Soften the constraints one at a time, keeping each of the others as it
is at that moment.  By \cref{cor:softening}, with
$p=q$ and $\omega=\e^{-\gamma_0}$, softening an inequality multiplies
the partition function by a factor in $[1,1+\e^{-\gamma_0}/(q-1)]$ and
softening an equality by a factor in $[1,1+(q-1)\e^{-\gamma_0}]$.  There
are at most $3\abs{E(H)}$ constraints, so
$Z_q(H)\le Z_{\rm soft}\le(1+(q-1)\e^{-\gamma_0})^{3\abs{E(H)}}Z_q(H)$.
Choose $\gamma_0$ with $3\log(1+(q-1)\e^{-\gamma_0})\le\delta$.
\end{proof}

\subsection{A first-moment criterion for gadgets}
\label{sub:leaf-criterion}

To realize the constraints of \cref{sub:signed-clones} in a graph of
maximum degree $\Delta$, we will replace every copy by a gadget that
behaves like a single vertex with $q$ colors, and join the gadgets by
paths.  In this subsection we obtain such gadgets from random bipartite
graphs, and reduce their construction to finding the global maximizers
of an explicit function.  We work with a general $q$-spin system with
symmetric pair interactions, which contains the Potts model as a
special case.

Let $W$ be a symmetric $q\times q$ matrix with nonnegative entries,
such that every row of $W$ has a positive entry.  From now on, a coloring of a graph $Q$ is any map
$\sigma:V(Q)\to[q]$, and its weight is
$\prod_{\{x,y\}\in E(Q)}W_{\sigma(x)\sigma(y)}$.  The product is over
all edges, so parallel edges are counted with multiplicity.  Let $Z(Q)$
be the total weight of all colorings of $Q$.

For $w\in(0,1)$, let $Q$ be the random bipartite graph of
\cref{sub:overview-compress} with degree $\Delta$ in place of $q+1$.
Thus $Q$ has $N/\Delta$ right vertices of degree $\Delta$, $wN/\Delta$
left vertices of degree $\Delta$ and $(1-w)N$ ports, and both sides
have $N$ half-edges, paired by a uniformly random perfect matching.  As
in \cref{sub:overview-compress}, for a coloring
of a bipartite graph we let $f=(f_1,\ldots,f_q)$ be the color
frequency vector of its ports, where $f_j$ is the fraction of the
ports with color $j$.

For a coloring of $Q$, let
$\alpha\in\mathbb R^q$ be the vector whose $i$th entry is the
fraction of the left vertices of degree $\Delta$ that have color $i$,
and define $\nu$ in the same way for the right vertices.  Let $\xi$ be the $q\times q$ matrix whose entry $\xi_{ij}$
is the fraction of the $N$ edges whose left end has color $i$ and
right end color $j$.  The row sums of $\xi$ form the color frequency
vector $\mu=w\alpha+(1-w)f$ of the left half-edges,
and the column sums form $\nu$.  We call
$\tau=(f,\alpha,\nu,\xi)$ the \emph{type} of the
coloring.

For a probability vector $\phi$, write
$\mathcal H(\phi)=-\sum_i\phi_i\log\phi_i$, with $0\log0=0$.  We use the same
notation $\mathcal H(\xi)=-\sum_{i,j}\xi_{ij}\log\xi_{ij}$ for a
nonnegative matrix $\xi$ whose entries sum to one.  A type is
\emph{feasible for $w$} if $f,\alpha,\nu$ are probability
vectors and $\xi$ is a nonnegative matrix with row sums
$\mu=w\alpha+(1-w)f$, column sums $\nu$, and $\xi_{ij}=0$
whenever $W_{ij}=0$.  Every coloring of $Q$ of positive weight has a
feasible type.  The definition also makes sense for real $w\in(0,1)$
and real entries that do not come from any coloring, and we use it in
this generality.  For a type $\tau$ feasible for $w$, let
\begin{align*}
 \Phi_w(\tau)=(1-w)\mathcal H(f)+\frac w\Delta\mathcal H(\alpha)
       +\mathcal H(\xi)-\mathcal H(\mu)
       -\Bigl(1-\frac1\Delta\Bigr)\mathcal H(\nu)
       +\sum_{i,j:\,W_{ij}>0}\xi_{ij}\log W_{ij}.
\end{align*}
The types feasible for $w$ form a compact set, on which $\Phi_w$ is
continuous.

The main result of this subsection is the following criterion.  If the
global maximizers of $\Phi_w$ have the right symmetry, then some fixed
graph has almost all of its weight on colorings whose vector $f$ is
close to the component $f$ of one of these maximizers.

\begin{lemma}[First-moment criterion]\label{lem:empirical-leaf-gadget}
Let $w\in(0,1)$, and suppose that
\begin{enumerate}[label=(\roman*)]
 \item the components $f$ of the global maximizers
 of $\Phi_w$ form a finite set $\{\pi_1,\ldots,\pi_k\}$, and
 \item for all $i,j\in[k]$, some permutation of the colors preserves
 $W$ and maps $\pi_i$ to $\pi_j$.
\end{enumerate}
Let $\delta>0$, let $N_0\ge1$ be an integer, and let $\eps>0$ be
smaller than $\frac12\norm{\pi_i-\pi_j}_1$ for all $i\ne j$.  Then there
is a simple bipartite graph $T$ of maximum degree at most $\Delta$ with
at least $N_0$ ports with the following properties, where $\Omega_i$
is the set of colorings of $T$ with $\norm{f-\pi_i}_1<\eps$:
\begin{enumerate}[label=(\alph*)]
 \item The sets $\Omega_1,\ldots,\Omega_k$ are pairwise disjoint and
 have equal total weight.
 \item The colorings in $\Omega_1\cup\cdots\cup\Omega_k$ have total
 weight at least $(1-\delta)Z(T)$.
\end{enumerate}
\end{lemma}

The proof of \cref{lem:empirical-leaf-gadget} uses two auxiliary
results.  For a type $\tau$, let $Z(Q;\tau)$ be the total weight of the
colorings of $Q$ of type $\tau$.  The first result shows that
$\Phi_w(\tau)$ is the exponential growth rate of $\E Z(Q;\tau)$, where
the expectation is over the random matching that forms the edges of $Q$.

\begin{lemma}\label{lem:type-first-moment}
Let $\tau$ be a type feasible for $w$ such that all the counts it
prescribes are integers.  Then
\begin{align*}
 \log\E Z(Q;\tau)=N\Phi_w(\tau)+O_q(\log(N+1)).
\end{align*}
\end{lemma}

\begin{proof}
For an integer $d\ge0$ and a probability vector $\phi$ with all
$d\phi_i$ integers, write $\binom d{d\phi}=d!/\prod_i(d\phi_i)!$.  A coloring $\sigma$
of the vertices of $Q$ has type $\tau$ exactly when two conditions
hold.  First, for every color $i$, exactly $(wN/\Delta)\alpha_i$
left vertices of degree $\Delta$, $(1-w)Nf_i$ ports and
$(N/\Delta)\nu_i$ right vertices have color $i$.  The number of
colorings satisfying this condition is
\begin{align*}
 \Gamma=\binom{wN/\Delta}{(wN/\Delta)\alpha}
   \binom{(1-w)N}{(1-w)Nf}
   \binom{N/\Delta}{(N/\Delta)\nu}.
\end{align*}
Second, for all $i,j$, exactly $N\xi_{ij}$ edges join a left vertex of
color $i$ to a right vertex of color $j$.

Fix a coloring $\sigma$ satisfying the first condition, and let $\rho$ be
the probability that the matching satisfies the second condition.
Under $\sigma$, exactly
$\Delta\cdot(wN/\Delta)\alpha_i+(1-w)Nf_i=N\mu_i$
left half-edges and exactly $N\nu_j$ right half-edges have color $i$
and $j$, respectively.  The matchings satisfying the second condition
correspond bijectively to the following choices.  For each $i$, split
the left half-edges of color $i$ into groups $X_{i1},\ldots,X_{iq}$ of
sizes $N\xi_{i1},\ldots,N\xi_{iq}$.  For each $j$, split the right
half-edges of color $j$ into groups $Y_{1j},\ldots,Y_{qj}$ of sizes
$N\xi_{1j},\ldots,N\xi_{qj}$.  Finally, match $X_{ij}$ with $Y_{ij}$
bijectively for all $i,j$.  Since there are $N!$ perfect matchings in
total,
\begin{align*}
 \rho=\frac1{N!}\prod_i\frac{(N\mu_i)!}{\prod_j(N\xi_{ij})!}
   \prod_j\frac{(N\nu_j)!}{\prod_i(N\xi_{ij})!}
   \prod_{i,j}(N\xi_{ij})!
  =\frac{\prod_i(N\mu_i)!\,\prod_j(N\nu_j)!}{N!\,\prod_{i,j}(N\xi_{ij})!}.
\end{align*}
Every coloring of type $\tau$ has weight
$\prod_{i,j:\,W_{ij}>0}W_{ij}^{N\xi_{ij}}$.  Hence
\begin{align*}
 \E Z(Q;\tau)=\Gamma\rho\prod_{i,j:\,W_{ij}>0}W_{ij}^{N\xi_{ij}}.
\end{align*}

It remains to take logarithms.  By Stirling's formula,
$\log d!=d\log d-d+O(\log(d+1))$ for integers $d\ge0$.  This gives
$\log\binom d{d\phi}=d\mathcal H(\phi)+O_q(\log(d+1))$, so
\begin{align*}
 \log\Gamma=N\Bigl[\frac w\Delta\mathcal H(\alpha)
   +(1-w)\mathcal H(f)+\frac1\Delta\mathcal H(\nu)\Bigr]
   +O_q(\log(N+1)).
\end{align*}
For $\log\rho$, the terms $-d$ from Stirling's formula cancel, because
$\sum_iN\mu_i=\sum_jN\nu_j=\sum_{i,j}N\xi_{ij}=N$.  For the same
reason, the terms with $\log N$ cancel after we write
$\log(N\phi)=\log N+\log\phi$.  Thus
\begin{align*}
 \log\rho
 &=\sum_iN\mu_i\log(N\mu_i)+\sum_jN\nu_j\log(N\nu_j)
   -N\log N-\sum_{i,j}N\xi_{ij}\log(N\xi_{ij})+O_q(\log(N+1))\\
 &=N\Bigl[\sum_i\mu_i\log\mu_i+\sum_j\nu_j\log\nu_j
   -\sum_{i,j}\xi_{ij}\log\xi_{ij}\Bigr]+O_q(\log(N+1))\\
 &=N\bigl[\mathcal H(\xi)-\mathcal H(\mu)-\mathcal H(\nu)\bigr]
   +O_q(\log(N+1)).
\end{align*}
Combining $\log\Gamma$, $\log\rho$ and the logarithm of the weight proves the
lemma.
\end{proof}

For a left vertex $x$ and a right vertex $y$ of $Q$, let $e_Q(x,y)$ be
the number of edges joining them, and let
\begin{align*}
 D(Q)=\sum_{x,y}\binom{e_Q(x,y)}2
\end{align*}
be the number of pairs of parallel edges.  The second result shows that
realizations of $Q$ with few parallel edges carry a constant fraction
of the expected weight.

\begin{lemma}\label{lem:leaf-parallel}
The realizations of $Q$ with more than $4q^2\Delta^2$ pairs of parallel
edges carry at most half of the expected weight, that is,
\begin{align*}
 \E\bigl[Z(Q)\,\one\{D(Q)>4q^2\Delta^2\}\bigr]\le\frac12\,\E Z(Q).
\end{align*}
\end{lemma}

\begin{proof}
Fix a coloring $\sigma$ of the vertices of $Q$, and let $\mu$ and
$\nu$ be the color frequency vectors of the left half-edges and of the
right vertices under $\sigma$.  Thus $N\mu_i$ left half-edges and
$N\nu_j$ right half-edges have color $i$ and $j$, respectively.  Let
$\xi$ be as in the type of $\sigma$, so that $N\xi_{ij}$ edges of $Q$ have left end of color $i$
and right end of color $j$.  The matrix $\xi$ depends on the matching,
and the weight of $\sigma$ in $Q$ is
$\prod_{i,j}W_{ij}^{N\xi_{ij}}$.

We condition on $\xi$.  The matching is then uniform
among the matchings giving this $\xi$.  Such a matching is obtained by
splitting the left half-edges of each color $i$ into uniformly random
groups $X_{i1},\ldots,X_{iq}$ of sizes $N\xi_{i1},\ldots,N\xi_{iq}$, splitting
the right half-edges of each color $j$ into uniformly random groups
$Y_{1j},\ldots,Y_{qj}$ of sizes $N\xi_{1j},\ldots,N\xi_{qj}$, and matching
$X_{ij}$ with $Y_{ij}$ by a uniformly random bijection for all $i,j$.
Now take two distinct left half-edges $h_1,h_2$ of color $i$ and two
distinct right half-edges $h_3,h_4$ of color $j$.  If $N\xi_{ij}\le1$, the
matching cannot pair $h_1$ with $h_3$ and $h_2$ with $h_4$, so suppose
that $N\xi_{ij}\ge2$.  The matching pairs
$h_1$ with $h_3$ and $h_2$ with $h_4$ exactly when
$h_1,h_2\in X_{ij}$, $h_3,h_4\in Y_{ij}$, and the bijection maps
$h_1,h_2$ to $h_3,h_4$.  So this happens with probability
\begin{align*}
 \frac{N\xi_{ij}(N\xi_{ij}-1)}{N\mu_i(N\mu_i-1)}
 \cdot\frac{N\xi_{ij}(N\xi_{ij}-1)}{N\nu_j(N\nu_j-1)}
 \cdot\frac1{N\xi_{ij}(N\xi_{ij}-1)}
 =\frac{N\xi_{ij}(N\xi_{ij}-1)}{N\mu_i(N\mu_i-1)\,N\nu_j(N\nu_j-1)}.
\end{align*}

Let $D_{ij}$ be the number of pairs of parallel edges whose left end
has color $i$ and right end color $j$.  Such a pair joins a left vertex
$x$ of degree $\Delta$ to a right vertex $y$, and it consists of two
edges $\{h_1,h_3\}$ and $\{h_2,h_4\}$ formed by half-edges $h_1\ne h_2$
at $x$ and $h_3\ne h_4$ at $y$.  There are at most $N\mu_i/\Delta$
choices of $x$, exactly $N\nu_j/\Delta$ choices of $y$, and at most
$\Delta^2$ choices of each of the pairs $(h_1,h_2)$ and $(h_3,h_4)$.
If $N\xi_{ij}\ge2$, then $N\mu_i\ge N\xi_{ij}$ and $N\nu_j\ge N\xi_{ij}$ give
\begin{align*}
 \E\bigl[D_{ij}\bigm|\xi\bigr]
 \le\frac{N\mu_i\,N\nu_j}{\Delta^2}\cdot\Delta^4\cdot
   \frac{N\xi_{ij}(N\xi_{ij}-1)}{N\mu_i(N\mu_i-1)\,N\nu_j(N\nu_j-1)}
 =\Delta^2\,\frac{N\xi_{ij}}{N\nu_j-1}\cdot\frac{N\xi_{ij}-1}{N\mu_i-1}
 \le2\Delta^2,
\end{align*}
and $D_{ij}=0$ if $N\xi_{ij}\le1$.  Summing over $i,j$ gives
\begin{align*}
 \E\bigl[D(Q)\bigm|\xi\bigr]\le2q^2\Delta^2,
\end{align*}
and Markov's inequality gives
\begin{align*}
 \Prb\bigl[D(Q)>4q^2\Delta^2\bigm|\xi\bigr]\le\frac12.
\end{align*}
Since the weight $\prod_{i,j}W_{ij}^{N\xi_{ij}}$ of $\sigma$ is determined
by $\xi$, averaging over $\xi$ gives
\begin{align*}
 \E\Bigl[\prod_{i,j}W_{ij}^{N\xi_{ij}}\cdot\one\{D(Q)>4q^2\Delta^2\}\Bigr]
 \le\frac12\,\E\prod_{i,j}W_{ij}^{N\xi_{ij}}.
\end{align*}
Summing over $\sigma$ proves the lemma.
\end{proof}

We now prove \cref{lem:empirical-leaf-gadget}.

\begin{proof}[Proof of \cref{lem:empirical-leaf-gadget}]
Without loss of generality, we may scale $W$ so that all its entries
are at most one, since scaling adds the same constant to $\Phi_w$ for
all types and multiplies the weights of all colorings of a fixed graph
by the same factor.

On any graph, the sets $\Omega_i$ are pairwise disjoint by the choice
of $\eps$.  A color permutation taking $\pi_i$ to $\pi_j$ preserves
weights and maps $\Omega_i$ bijectively to $\Omega_j$.
It remains to construct a simple graph on which the other colorings
have total weight at most $\delta Z(T)$.

Put $\Phi_*=\max_\tau\Phi_w(\tau)$, where the maximum is over the
types feasible for $w$, and call a type $\tau$ \emph{bad} if
$\norm{f-\pi_i}_1\ge\eps/2$ for every $i$.  Since bad types are not
maximizers and form a closed subset of a compact set, there is
$\gamma>0$ with $\Phi_w(\tau)\le\Phi_*-3\gamma$ for all bad types $\tau$
feasible for $w$.  The number $w$ may be irrational, and we will use
the random graph for a rational $w'$ close to $w$.  So we need this gap
also near $w$, with $\Phi_*$ still defined at $w$.  We claim that there
is $\rho>0$ such that $\Phi_{w'}(\tau)\le\Phi_*-2\gamma$ for every $w'$
with $\abs{w'-w}<\rho$ and every bad type $\tau$ feasible for $w'$.
Otherwise there are $w_k\to w$ and bad types $\tau_k$ feasible for
$w_k$ with $\Phi_{w_k}(\tau_k)>\Phi_*-2\gamma$.  A subsequence converges
to a bad type feasible for $w$ with $\Phi_w\ge\Phi_*-2\gamma$, since
feasibility and badness are closed conditions and $(w,\tau)\mapsto
\Phi_w(\tau)$ is continuous.  This is a contradiction.

To apply \cref{lem:type-first-moment} we need a type whose counts are
integers, so we approximate a maximizer by a rational type.  Take a
maximizing type $\tau^*$ at $w$, and write its edge frequencies
as $\xi^*_{ij}=\mu_i^*\xi^*_{j|i}$, where $(\xi^*_{j|i})_j$ is a
probability vector for each $i$. If $\mu_i^*=0$, take any such vector
supported on $\{j:W_{ij}>0\}$. Approximate $w$ by a rational
$w'\in(0,1)$ and approximate $f^*,\alpha^*$ and all the vectors
$(\xi^*_{j|i})_j$ by rational probability vectors $f',\alpha'$
and $(\xi'_{j|i})_j$ supported on the corresponding allowed coordinates.
Set $\mu'=w'\alpha'+(1-w')f'$,
$\xi'_{ij}=\mu'_i\xi'_{j|i}$ and $\nu'_j=\sum_i\xi'_{ij}$. These
data give a rational type $\tau'$ feasible for $w'$. As the
approximations converge, $\Phi_{w'}(\tau')$ converges to
$\Phi_w(\tau^*)=\Phi_*$. We may therefore fix $w',\tau'$ with
$\abs{w'-w}<\rho$ and $\Phi_{w'}(\tau')\ge\Phi_*-\gamma$.

From now on, $Q$ is the random graph for $w'$.  All the numbers
$N/\Delta$, $w'N/\Delta$, $(1-w')N$, $(w'N/\Delta)\alpha'_i$,
$(1-w')Nf'_i$, $(N/\Delta)\nu'_j$ and $N\xi'_{ij}$ are rational
multiples of $N$, so they are all integers when $N$ runs through the
multiples of a suitable fixed integer.  For such $N$, let
$Z_{\rm bad}(Q)=\sum_{\tau\text{ bad}}Z(Q;\tau)$ be the total weight of
the colorings of $Q$ of bad type.  By \cref{lem:type-first-moment},
\begin{align*}
 \E Z(Q)\ge\E Z(Q;\tau')\ge\exp\bigl(N(\Phi_*-\gamma)-O(\log N)\bigr).
\end{align*}
A type of a coloring of $Q$ is determined by its $3q+q^2$ counts, each
in $\{0,1,\ldots,N\}$, so there are at most $(N+1)^{q^2+3q}$ such types.
Only the types of colorings of positive weight contribute, and these
types are feasible for $w'$ and have integer counts.  So by
\cref{lem:type-first-moment} and the gap, every such bad type $\tau$
satisfies $\E Z(Q;\tau)\le\exp\bigl(N(\Phi_*-2\gamma)+O(\log N)\bigr)$,
and hence
\begin{align*}
 \E Z_{\rm bad}(Q)
 \le(N+1)^{q^2+3q}\exp\bigl(N(\Phi_*-2\gamma)+O(\log N)\bigr)
 =\exp\bigl(N(\Phi_*-2\gamma)+O(\log N)\bigr).
\end{align*}
Therefore
\begin{align}\label{eq:first-moment-ratio}
 \frac{\E Z_{\rm bad}(Q)}{\E Z(Q)}\le\e^{-\gamma N+O(\log N)}\longrightarrow0.
\end{align}
Let $W_{\min}$ be the smallest positive entry of the scaled matrix $W$.
By \eqref{eq:first-moment-ratio}, we may fix $N$ with
$(1-w')N\ge\max\{N_0,16q^2\Delta^2/\eps\}$ and $2W_{\min}^{-4q^2\Delta^2}\E Z_{\rm bad}(Q)/\E Z(Q)\le\delta$.

Summing over the realizations $Q$ with $Z(Q)>0$,
\cref{lem:leaf-parallel} gives
\begin{align*}
 \sum_Q\Prb(Q)Z(Q)\one\{D(Q)\le4q^2\Delta^2\}\ge\frac12\E Z(Q)>0,
\end{align*}
and clearly
\begin{align*}
 \sum_Q\Prb(Q)Z(Q)\one\{D(Q)\le4q^2\Delta^2\}\cdot\frac{Z_{\rm bad}(Q)}{Z(Q)}
 \le\E Z_{\rm bad}(Q).
\end{align*}  Hence some
realization $Q$ with $D(Q)\le4q^2\Delta^2$ satisfies
$Z_{\rm bad}(Q)/Z(Q)\le2\,\E Z_{\rm bad}(Q)/\E Z(Q)$.  Now, as long as
$Q$ has two edges with the same endpoints, delete one of them.  This
takes at most $4q^2\Delta^2$ deletions, and every pair of adjacent
vertices keeps one edge, so the colorings of positive weight do not
change.  Each deletion multiplies the weight of a positive-weight
coloring by a number in $[1,W_{\min}^{-1}]$.  So the fraction of the
weight on bad types grows by a factor of at most
$W_{\min}^{-4q^2\Delta^2}$, and it is at most $\delta$ after the
deletions.  Deletions do not increase degrees, and a port is never in a pair of
parallel edges.  The resulting graph is $T$.  A deletion may turn a
left vertex of degree $\Delta$ into a new port.  Let $N_{\rm new}$ be
the number of ports of $T$ that are not ports of $Q$, so
$N_{\rm new}\le4q^2\Delta^2$.  For a
coloring, the color frequency vector of the ports of $T$ is the
average of that of the $(1-w')N$ ports of $Q$ and that of the new
ports, weighted by $(1-w')N$ and $N_{\rm new}$.  So the two differ by at
most $2N_{\rm new}/((1-w')N+N_{\rm new})\le\eps/2$ in $\ell_1$ distance,
since $(1-w')N\ge16q^2\Delta^2/\eps$.  Hence every coloring outside
$\Omega_1\cup\cdots\cup\Omega_k$ has bad type as a coloring of $Q$,
which proves (b).
\end{proof}

\subsection{Verifying the criterion for the Potts model}
\label{sub:leaf-bulk}

In this subsection we verify the conditions of
\cref{lem:empirical-leaf-gadget} for the Potts model.

We first reduce finding the global maximizers of $\Phi_w$ to a
maximization over a single vector, for every matrix $W$ as in
\cref{sub:leaf-criterion}.  Put $P=\Delta/(\Delta-1)$.  For a nonzero
vector $z\in[0,\infty)^q$, let
\begin{align}\label{eq:Psi-objective}
 \Psi_w(z)=
 (1-w)\log\sum_i(Wz)_i
 +\frac w\Delta\log\sum_i(Wz)_i^\Delta
 -\log\norm z_P ,
\end{align}
where $\norm z_P=(\sum_iz_i^P)^{1/P}$.  This is finite, because
$Wz\ne0$ when every row of $W$ has a positive entry, and it does not
change when $z$ is multiplied by a positive number.

\begin{lemma}\label{lem:phi-psi}
Let $W$ and $w$ be as in \cref{sub:leaf-criterion}.  Then
\begin{align}\label{eq:Phi-Psi}
 \max_{\tau\text{ feasible for }w}\Phi_w(\tau)
 =\max_{z\in[0,\infty)^q\setminus\{0\}}\Psi_w(z),
\end{align}
and the components $f$ of the maximizers of
$\Phi_w$ are exactly the vectors $Wz/\sum_i(Wz)_i$ for $z$ maximizing
$\Psi_w$.
\end{lemma}

\begin{proof}
For a feasible type $\tau$ and $z\in[0,\infty)^q$ with $\norm z_P=1$, put
\begin{align*}
 \Phi_w(\tau;z)
 &=\Phi_w(\tau)+\frac1P\mathcal H(\nu)+\sum_j\nu_j\log z_j\\
 &=(1-w)\mathcal H(f)+\frac w\Delta\mathcal H(\alpha)
   +\mathcal H(\xi)-\mathcal H(\mu)
   +\sum_{i,j}\xi_{ij}\log W_{ij}+\sum_j\nu_j\log z_j,
\end{align*}
where the second line uses $1/P=1-1/\Delta$.  Here we put
$\log0=-\infty$, and a term with zero coefficient is zero.  Since
$\sum_jz_j^P=1$, Jensen's inequality for the logarithm
gives
\begin{align*}
 \sum_j\nu_j\log z_j
 &=\frac1P\sum_{j:\,\nu_j>0}\nu_j\Bigl(\log\frac{z_j^P}{\nu_j}+\log\nu_j\Bigr)
 \le\frac1P\Bigl(\log\sum_{j:\,\nu_j>0}z_j^P-\mathcal H(\nu)\Bigr)\\
 &\le\frac1P\Bigl(\log\sum_jz_j^P-\mathcal H(\nu)\Bigr)
 =-\frac1P\mathcal H(\nu),
\end{align*}
with equality if and only if $z_j^P=\nu_j$ for all $j$.  Hence
\begin{align}\label{eq:Phi-max-z}
 \Phi_w(\tau)=\max_{\norm z_P=1}\Phi_w(\tau;z),
 \qquad\text{attained exactly at }z=\nu^{1/P}.
\end{align}
For every such $z$, we claim that
\begin{align}\label{eq:Phi-max-tau}
 \max_\tau\Phi_w(\tau;z)=\Psi_w(z),
\end{align}
and that the unique maximizing type is given by
\begin{align}\label{eq:optimal-type}
 f_i&=\frac{(Wz)_i}{\sum_k(Wz)_k},\qquad
 \alpha_i=\frac{(Wz)_i^\Delta}{\sum_k(Wz)_k^\Delta},\\
 \xi_{ij}&=
 \begin{cases}
  \mu_i W_{ij}z_j/(Wz)_i,&(Wz)_i>0,\\
  0,&(Wz)_i=0,
 \end{cases}
 \qquad
 \nu_j=\sum_i\xi_{ij}.
 \notag
\end{align}
Here $\mu=w\alpha+(1-w)f$. These formulas give a
feasible type since the row sums of $\xi$ are $\mu$ and its entries
vanish wherever $W_{ij}=0$.
If $\Phi_w(\tau;z)=-\infty$, then $\Phi_w(\tau;z)\le\Psi_w(z)$ holds
trivially, since $\Psi_w(z)$ is finite.  Otherwise, $\xi_{ij}>0$
implies $W_{ij}>0$ by feasibility and $z_j>0$ since $\nu_j\ge\xi_{ij}>0$.
So each row with $\mu_i>0$ has $(Wz)_i>0$.  For such $i$ let $\xi_{j|i}=\xi_{ij}/\mu_i$.  Since
$\xi_{ij}=\mu_i\xi_{j|i}$,
$\mathcal H(\xi)-\mathcal H(\mu)
=-\sum_{i:\,\mu_i>0}\mu_i\sum_j\xi_{j|i}\log\xi_{j|i}$.
By Jensen's inequality for each $i$, applied on the coordinates with
$\xi_{j|i}>0$,
\begin{align*}
 \mathcal H(\xi)-\mathcal H(\mu)
   +\sum_{i,j}\xi_{ij}\log W_{ij}+\sum_j\nu_j\log z_j
 &=\sum_{i:\,\mu_i>0}\mu_i\sum_{j:\,\xi_{j|i}>0}\xi_{j|i}\log\frac{W_{ij}z_j}{\xi_{j|i}}\\
 &\le\sum_{i:\,\mu_i>0}\mu_i\log\sum_{j:\,\xi_{j|i}>0}W_{ij}z_j\\
 &\le\sum_{i:\,\mu_i>0}\mu_i\log\sum_jW_{ij}z_j
 =\sum_i\mu_i\log(Wz)_i,
\end{align*}
with equality if and only if $\xi_{j|i}=W_{ij}z_j/(Wz)_i$ for all
such $i$ and all $j$.  We split $\mu=(1-w)f+w\alpha$ in the last sum.
Applying Jensen's inequality in the same way to $f$ with the weights
$(Wz)_i$ and to $\alpha$ with the weights $(Wz)_i^\Delta$, we obtain
\begin{align*}
 \Phi_w(\tau;z)
 &\le(1-w)\Bigl[\mathcal H(f)+\sum_if_i\log(Wz)_i\Bigr]
 +\frac w\Delta\Bigl[\mathcal H(\alpha)+\sum_i\alpha_i\log(Wz)_i^\Delta\Bigr]\\
 &\le(1-w)\log\sum_i(Wz)_i+\frac w\Delta\log\sum_i(Wz)_i^\Delta
 =\Psi_w(z),
\end{align*}
with equality in the last step if and only if $f$ and $\alpha$ are as
in \eqref{eq:optimal-type}.  Together with the equality condition for
$\xi_{j|i}$, this gives \eqref{eq:optimal-type}, including zero mass in
each row with $(Wz)_i=0$.  This proves \eqref{eq:Phi-max-tau}.  Taking
the maximum over $\tau$ and $z$ in \eqref{eq:Phi-max-z} and
\eqref{eq:Phi-max-tau} gives \eqref{eq:Phi-Psi}.

If $\tau$ maximizes $\Phi_w$, taking $z=\nu^{1/P}$ makes
$\Phi_w(\tau)=\Phi_w(\tau;z)\le\Psi_w(z)\le\max\Phi_w$, so $z$
maximizes $\Psi_w$ and $\tau$ has the form \eqref{eq:optimal-type}.
Conversely, for a maximizing $z$ scaled to $\norm z_P=1$, the type
given by \eqref{eq:optimal-type} satisfies
$\Phi_w(\tau)\ge\Phi_w(\tau;z)=\max\Phi_w$, so it is a maximizing
type. Reading $f$ in \eqref{eq:optimal-type} proves the assertion
about $f$.
\end{proof}

We now consider the Potts matrix $W$, with $W_{ii}=B$ and
$W_{ij}=1$ for $i\ne j$.  The weight of a coloring $\sigma$ is then
$B^{m(\sigma)}$, with parallel edges counted with multiplicity, so
$Z(G)=Z_{q,B}(G)$.

Fix $r\in(0,1)$ with
\begin{align}\label{eq:r-root}
 (1-B)(1+r+\cdots+r^{\Delta-2})=q-1+B r^{\Delta-1}.
\end{align}
Such an $r$ exists because both sides are continuous in $r$.  At $r=0$
the left-hand side $1-B$ is smaller than the right-hand side
$q-1$.  At $r=1$ the left-hand side $(\Delta-1)(1-B)$ is larger than
the right-hand side $q-1+B$, because $\Delta(1-B)>q$.  For
$i\in[q]$ let
\begin{align}\label{eq:b-vector}
 \pi_i=\frac{\one_q}{q}+\lambda\Bigl(e_i-\frac{\one_q}{q}\Bigr),
 \qquad\lambda=\frac{1-r}{1+(q-1)r},
\end{align}
where $\one_q\in\mathbb R^q$ is the all-ones vector.  Equivalently, $\pi_i$ is the probability vector with entry $1/(1+(q-1)r)$
at coordinate $i$ and $r/(1+(q-1)r)$ elsewhere.  Since
$\norm{\pi_i-\pi_j}_1=2\lambda$ for $i\ne j$, the $\ell_1$ balls of
radius $\eps<\lambda$ around $\pi_1,\ldots,\pi_q$ are disjoint.

Put
\begin{align*}
 w=\frac{1+(q-1)r^\Delta}{q-1+r^\Delta}.
\end{align*}
Since $q\ge3$ and $0<r<1$, we have $0<w<1$.  The next lemma verifies
condition~(i) of \cref{lem:empirical-leaf-gadget} for this $w$.

\begin{lemma}\label{lem:potts-leaf-maximizers}
The maximizers of $\Psi_w$ are exactly the positive multiples of the
permutations of $(r^{\Delta-1},1,\ldots,1)$.  Consequently, the
components $f$ of the maximizers of $\Phi_w$ are exactly
$\pi_1,\ldots,\pi_q$.
\end{lemma}

\begin{proof}
Put $\zeta=r^{\Delta-1}$ and $z^*=(\zeta,1,\ldots,1)$.  Multiplying
\eqref{eq:r-root} by $1-r$ gives
\begin{align}\label{eq:root-identity}
 (1-B)(1-\zeta)=(1-r)(q-1+B\zeta).
\end{align}

Since $\Psi_w$ does not change when $z$ is multiplied by a positive
number, it suffices to consider $z$ with $\sum_iz_i=q-1+\zeta$, which
is the sum of the entries of $z^*$.  For such $z$,
\begin{align*}
 (Wz)_i=\sum_jz_j-(1-B)z_i=(q-1+B\zeta)X(z_i),
 \qquad
 X(x)=\frac{q-1+\zeta-(1-B)x}{q-1+B\zeta},
\end{align*}
for $0\le x\le q-1+\zeta$.  Thus $X$ is affine and positive on
$[0,q-1+\zeta)$, with $X(\zeta)=1$ and, by \eqref{eq:root-identity},
$X(1)=r$.  Moreover $\sum_i(Wz)_i=(q-1+B)(q-1+\zeta)$ does not
depend on $z$.  Put
\begin{align*}
 \mathcal U(z)=\sum_iX(z_i)^\Delta,\qquad
 \mathcal V(z)=\sum_iz_i^P.
\end{align*}
Then $\Psi_w(z)=\frac w\Delta\log\mathcal U(z)-\frac1P\log\mathcal V(z)$
plus a constant.  We first show that, for all such $z$,
\begin{align}\label{eq:UV-linear}
 \frac{\mathcal U(z)}\Delta-\frac{\mathcal V(z)}P
 \le\frac{\mathcal U(z^*)}\Delta-\frac{\mathcal V(z^*)}P,
\end{align}
with equality if and only if $z$ is a permutation of $z^*$.

Write $\mathcal U(z)/\Delta-\mathcal V(z)/P=\sum_iu(z_i)$, where
\begin{align*}
 u(x)=\frac{X(x)^\Delta}{\Delta}-\frac{x^P}{P},\qquad 0\le x\le q-1+\zeta.
\end{align*}
Using $P-1=1/(\Delta-1)$ and $\zeta^{1/(\Delta-1)}=r$, we get
\begin{align*}
 u'(x)=-\frac{(1-B)X(x)^{\Delta-1}}{q-1+B\zeta}-x^{P-1},\qquad
 u'(\zeta)=-\frac{1-B}{q-1+B\zeta}-r,\qquad
 u'(1)=-\frac{(1-B)\zeta}{q-1+B\zeta}-1.
\end{align*}
By \eqref{eq:root-identity}, $u'(\zeta)-u'(1)
=1-r-(1-B)(1-\zeta)/(q-1+B\zeta)=0$.  Since
$\zeta^P=r^\Delta$ and $\frac1\Delta+\frac1P=1$, and again by
\eqref{eq:root-identity},
\begin{align*}
 u(1)-u(\zeta)
 =\frac{r^\Delta-1}\Delta-\frac{1-r^\Delta}P
 =-(1-r^\Delta)
 =-(1-r)-r(1-\zeta)
 =u'(\zeta)(1-\zeta).
\end{align*}
Hence the line $\mathcal T$ through $(\zeta,u(\zeta))$ and $(1,u(1))$
is tangent to $u$ at both points.  Let $\varphi=u-\mathcal T$, so that
$\varphi(\zeta)=\varphi(1)=\varphi'(\zeta)=\varphi'(1)=0$.  Next,
\begin{align*}
 u''(x)=\frac{(1-B)^2(\Delta-1)}{(q-1+B\zeta)^2}X(x)^{\Delta-2}
 -\frac{x^{P-2}}{\Delta-1}.
\end{align*}
Since $2-P=(\Delta-2)/(\Delta-1)$, on $(0,q-1+\zeta)$ the sign of
$u''(x)$ is the sign of
$h(x)-(q-1+B\zeta)^2/((1-B)(\Delta-1))^2$, where
$h(x)=X(x)^{\Delta-2}x^{(\Delta-2)/(\Delta-1)}$.  The function $\log h$
is strictly concave there, so $u''$ has at most two zeros, and
$u''<0$ near $0$ because $x^{P-2}\to\infty$ as $x\to0$.  By Rolle's
theorem, $\varphi'$ vanishes at some $x_0\in(\zeta,1)$, and then $\varphi''=u''$
vanishes in $(\zeta,x_0)$ and in $(x_0,1)$.  Hence $u''$ has exactly
two zeros $x_1<x_2$, with $\zeta<x_1<x_0<x_2<1$.  Since $\log h$ is
strictly concave and takes the same value at $x_1$ and $x_2$, we have
$u''>0$ on $(x_1,x_2)$ and $u''<0$ on $(0,x_1)$ and on
$(x_2,q-1+\zeta)$.  So $\varphi'$ is
decreasing on $(0,x_1)$, increasing on $(x_1,x_2)$ and decreasing on
$(x_2,q-1+\zeta)$.  Since $\varphi'(\zeta)=\varphi'(x_0)=\varphi'(1)=0$, this gives
\begin{align*}
 \varphi'>0\ \text{on }(0,\zeta)\cup(x_0,1),\qquad
 \varphi'<0\ \text{on }(\zeta,x_0)\cup(1,q-1+\zeta).
\end{align*}
As $\varphi(\zeta)=\varphi(1)=0$, we get $u\le\mathcal T$ on $[0,q-1+\zeta]$, with
equality only at $\zeta$ and $1$.  Since $\mathcal T$ is affine, $\sum_iz_i=\sum_iz^*_i$ and
$u=\mathcal T$ at the entries of $z^*$,
\begin{align*}
 \sum_iu(z_i)\le\sum_i\mathcal T(z_i)=\sum_i\mathcal T(z^*_i)
 =\sum_iu(z^*_i),
\end{align*}
which is \eqref{eq:UV-linear}.  Equality holds only if every $z_i$ is
$\zeta$ or $1$.  If $k$ entries equal $\zeta$, then
$k\zeta+(q-k)=q-1+\zeta$ gives $(k-1)(1-\zeta)=0$, so $k=1$ and $z$ is
a permutation of $z^*$.

Now we use the choice of $w$.  Since $X(\zeta)=1$, $X(1)=r$ and
$\zeta^P=r^\Delta$,
\begin{align*}
 \mathcal U(z^*)=1+(q-1)r^\Delta,\qquad
 \mathcal V(z^*)=q-1+r^\Delta,
\end{align*}
so $w=\mathcal U(z^*)/\mathcal V(z^*)$.  Dividing \eqref{eq:UV-linear}
by $\mathcal U(z^*)/\Delta$, and using
$\Delta\mathcal V(z^*)/(P\,\mathcal U(z^*))=(\Delta-1)/w$ and
Bernoulli's inequality, which applies because $(\Delta-1)/w>1$,
\begin{align*}
 \frac{\mathcal U(z)}{\mathcal U(z^*)}
 \le1+\frac{\Delta-1}w\Bigl(\frac{\mathcal V(z)}{\mathcal V(z^*)}-1\Bigr)
 \le\Bigl(\frac{\mathcal V(z)}{\mathcal V(z^*)}\Bigr)^{(\Delta-1)/w}.
\end{align*}
Taking logarithms and multiplying by $w/\Delta$, and using
$(\Delta-1)/\Delta=1/P$, we get $\Psi_w(z)\le\Psi_w(z^*)$, with equality only
if equality holds in \eqref{eq:UV-linear}.  So the maximizers of
$\Psi_w$ are exactly the positive multiples of the permutations of
$z^*$.

Finally, $(Wz^*)_i=(q-1+B\zeta)X(z^*_i)$ equals $q-1+B\zeta$
at the entry $\zeta$ and $(q-1+B\zeta)r$ elsewhere.  By
\cref{lem:phi-psi}, the components $f$ of the maximizers of $\Phi_w$
are obtained by normalizing $(1,r,\ldots,r)$ and its permutations,
which gives exactly $\pi_1,\ldots,\pi_q$.
\end{proof}

By \cref{lem:potts-leaf-maximizers}, hypothesis~(i) of
\cref{lem:empirical-leaf-gadget} holds with $k=q$ and the vectors
$\pi_1,\ldots,\pi_q$.  Hypothesis~(ii) holds because permuting the
colors preserves the Potts matrix, and the transposition of $i$ and $j$
maps $\pi_i$ to $\pi_j$.  Since $\frac12\norm{\pi_i-\pi_j}_1=\lambda$ for
$i\ne j$, \cref{lem:empirical-leaf-gadget} gives the following gadget.
Recall that the ports of a bipartite graph are its left vertices of
degree one, and that for a coloring, $f$ is the color frequency
vector of the ports.

\begin{proposition}\label{prop:leaf-gadget}
Let $\eps\in(0,\lambda)$, let $\delta>0$, and let $N_0\ge1$ be an
integer.  Then there is a simple bipartite graph $T$ of maximum degree
at most $\Delta$ with at least $N_0$ ports, with the following
properties, where $\Omega_i$ is the set of colorings of $T$ with
$\norm{f-\pi_i}_1<\eps$:
\begin{enumerate}[label=(\alph*)]
 \item The sets $\Omega_1,\ldots,\Omega_q$ are pairwise disjoint and
 have equal total weight.
 \item The colorings in $\Omega_1\cup\cdots\cup\Omega_q$ have total
 weight at least $(1-\delta)Z_{q,B}(T)$.
\end{enumerate}
\end{proposition}

For $B=0$ and $\Delta=q+1$, the colorings of positive weight are
the proper colorings, each of weight $1$.  So \cref{lem:leaf-gadget} is
this case of \cref{prop:leaf-gadget}, with each $\Omega_i$ restricted to
proper colorings.

\begin{remark}
If $B$ and the accuracy parameters are rational, a graph $T$ as in
\cref{prop:leaf-gadget} can be found by exhaustive search.
The vectors $\pi_i$ are algebraic, so membership in each
$\Omega_i$ is decidable, and the weights are rational.
The proposition ensures that the search terminates.
\end{remark}

\subsection{Implementing the constraints by paths}
\label{sub:weak-paths}

As in \cref{sub:overview-compress}, every vertex $x$ of $\widetilde H$
will be replaced by its own copy of the graph $T$ of
\cref{prop:leaf-gadget}, with the two sides exchanged if $x$ lies on
the right, so that the ports lie on the side of $x$. We say that a coloring of $T$ in
$\Omega_i$ has \emph{phase} $i$, where $\pi_1,\ldots,\pi_q$ and
$\lambda$ are as in \eqref{eq:b-vector}.  Copies of $T$ will be joined
by paths between their ports.  The next lemma is
\cref{lem:weak-paths} for general $B$ and $\Delta$.

\begin{lemma}\label{lem:random-endpoints}
Let $\vartheta>0$, and put $\Lambda_0=1+2\gamma_0/\lambda^2$.  For each
sign $\varsigma\in \set{+1,-1}$ there are integers $\ell_\varsigma\ge3$ with
$(-1)^{\ell_\varsigma}=\varsigma$ and $K_\varsigma\ge1$ and a constant
$c_\varsigma>0$, and there is $\eps\in(0,\lambda)$ not depending on
$\varsigma$, such that the following holds for every graph $T$ given by
\cref{prop:leaf-gadget} with this $\eps$.  Join two copies of $T$ by
$K_\varsigma$ paths of length $\ell_\varsigma$ with new interiors.  For
colorings $\sigma,\sigma'$ of the two copies, let $Z(\sigma,\sigma')$ be
the total weight of the colorings of the path interiors.  Then
$c_\varsigma Z(\sigma,\sigma')\in[\e^{-\Lambda_0},\e^{\Lambda_0}]$.  If
moreover the endpoints of the paths are independent uniformly random
ports of the respective copies, and $\sigma\in\Omega_i$,
$\sigma'\in\Omega_j$, then
\begin{align*}
 \E\bigl|c_\varsigma Z(\sigma,\sigma')-\e^{\varsigma\gamma_0\one\{i=j\}}\bigr|
 \le\vartheta,
\end{align*}
where the expectation is over the endpoints.
\end{lemma}

\begin{proof}
Put $\gamma=\varsigma\gamma_0/\lambda^2$.  By \eqref{eq:b-vector}, since
$\one_q$ is orthogonal to $e_i-\one_q/q$,
$\pi_i\cdot\pi_j=(1-\lambda^2)/q+\lambda^2\one\{i=j\}$, so
\begin{align}\label{eq:kappa-def}
 \exp\bigl(\gamma\,\pi_i\cdot\pi_j\bigr)
 =\e^{\varsigma\gamma_0(1-\lambda^2)/(q\lambda^2)}\,
  \e^{\varsigma\gamma_0\one\{i=j\}}.
\end{align}

Given the colors $x,y$ of the ends of a path of length $\ell$, the
colorings of its interior have total weight $(W^\ell)_{xy}$, where the
weight counts the edges of the path and $W$ is the Potts matrix from
\cref{sub:leaf-bulk}.  The vector $\one_q$ is an eigenvector of $W$ with
eigenvalue $q-1+B$, and every vector orthogonal to $\one_q$ is an
eigenvector with eigenvalue $-(1-B)$.  Hence
\begin{align*}
 (W^\ell)_{xy}=A_\ell+(B-1)^\ell\one\{x=y\},
 \qquad
 A_\ell=\frac{(q-1+B)^\ell-(B-1)^\ell}{q}.
\end{align*}
Since $0<1-B<q-1+B$, we have $A_\ell>0$ and
$(1-B)^\ell/A_\ell\to0$ as $\ell\to\infty$.  For $\ell$ with
$(1-B)^\ell<A_\ell$, put
$\chi_\ell=\log\bigl(1+(B-1)^\ell/A_\ell\bigr)$, which has the sign
$(-1)^\ell$ and tends to $0$.  Let $a_k$ and $b_k$ be the endpoints of
the $k$th path, and let $K_=$ be the number of $k$ for which
$a_k$ and $b_k$ have the same color.  The interiors of different paths
are disjoint, so for $K$ paths of length $\ell$, multiplying
$(W^\ell)_{xy}=A_\ell\exp(\chi_\ell\one\{x=y\})$ over the paths gives
\begin{align*}
 Z(\sigma,\sigma')=A_\ell^K\exp(\chi_\ell K_=).
\end{align*}

Choose $\ell\ge3$ with $(-1)^\ell=\varsigma$ and $(1-B)^\ell<A_\ell$,
and let $K$ be the nearest positive integer to $\gamma/\chi_\ell$, so
that $\abs{K\chi_\ell-\gamma}\le\abs{\chi_\ell}$.  Since $K\to\infty$ as
$\chi_\ell\to0$, we may take $\ell$ so large that $\abs{\chi_\ell}\le1$ and
\begin{align}\label{eq:path-length-choice}
 \e^{\Lambda_0}\Bigl(\abs{\chi_\ell}+\frac{\abs \gamma}{2\sqrt{K}}\Bigr)
 \le\frac{\vartheta\e^{-\gamma_0/\lambda^2}}2 .
\end{align}
Choose $\eps\in(0,\lambda)$ with
$2\e^{\Lambda_0}\abs \gamma\eps\le\vartheta\e^{-\gamma_0/\lambda^2}/2$.
Since $\abs \gamma$ does not depend on $\varsigma$, neither does $\eps$.
Put $\ell_\varsigma=\ell$, $K_\varsigma=K$ and $c_\varsigma=A_\ell^{-K}
\e^{-\varsigma\gamma_0(1-\lambda^2)/(q\lambda^2)}$.  By \eqref{eq:kappa-def},
\begin{align*}
 c_\varsigma Z(\sigma,\sigma')
 =\exp\Bigl(\chi_\ell K_=-\frac{\varsigma\gamma_0(1-\lambda^2)}{q\lambda^2}\Bigr),
 \qquad
 \e^{\varsigma\gamma_0\one\{i=j\}}
 =c_\varsigma A_\ell^K\exp\bigl(\gamma\,\pi_i\cdot\pi_j\bigr).
\end{align*}
Since $0\le K_=\le K$ and
$\abs{K\chi_\ell}\le\abs \gamma+\abs{\chi_\ell}\le1+\gamma_0/\lambda^2$, the first
exponent has absolute value at most $\Lambda_0$, which proves the first
assertion.  Also $\abs{\gamma\,\pi_i\cdot\pi_j}\le\abs \gamma$, and on
$[-\Lambda_0,\Lambda_0]$ the exponential function is
$\e^{\Lambda_0}$-Lipschitz.

Now let the endpoints be random, and let $f,f'$ be the color
frequency vectors of the ports under $\sigma,\sigma'$.  For each $k$ the ports
$a_k,b_k$ are independent and uniform, so they have the same color with
probability $f\cdot f'$, independently over $k$.  Hence,
by the Cauchy--Schwarz inequality and the variance of the binomial
distribution,
$\E\abs{K_=/K-f\cdot f'}
\le\sqrt{f\cdot f'(1-f\cdot f')/K}\le1/(2\sqrt{K})$.
Writing
$\chi_\ell K_=-\gamma f\cdot f'
=(K\chi_\ell-\gamma)\frac{K_=}{K}
+\gamma\bigl(\frac{K_=}{K}-f\cdot f'\bigr)$,
we get
\begin{align}\label{eq:exponent-sampling}
 \E\bigl|\chi_\ell K_=-\gamma f\cdot f'\bigr|
 \le\abs{\chi_\ell}+\frac{\abs \gamma}{2\sqrt{K}}.
\end{align}
Since $\sigma\in\Omega_i$ and $\sigma'\in\Omega_j$,
\begin{align}\label{eq:dot-product-error}
 \abs{f\cdot f'-\pi_i\cdot\pi_j}
 \le\abs{(f-\pi_i)\cdot f'}+\abs{\pi_i\cdot(f'-\pi_j)}
 \le\norm{f-\pi_i}_1+\norm{f'-\pi_j}_1<2\eps .
\end{align}
By the Lipschitz bound, \eqref{eq:exponent-sampling},
\eqref{eq:dot-product-error} and \eqref{eq:path-length-choice},
\begin{align*}
 \E\bigl|\exp(\chi_\ell K_=)-\exp(\gamma\,\pi_i\cdot\pi_j)\bigr|
 \le\e^{\Lambda_0}\Bigl(\abs{\chi_\ell}+\frac{\abs \gamma}{2\sqrt{K}}
 +2\abs \gamma\eps\Bigr)
 \le\vartheta\e^{-\gamma_0/\lambda^2}.
\end{align*}
Multiplying by $c_\varsigma A_\ell^K
=\e^{-\varsigma\gamma_0(1-\lambda^2)/(q\lambda^2)}\le\e^{\gamma_0/\lambda^2}$
proves the second assertion.
\end{proof}

\Cref{lem:random-endpoints} fixes the colorings of the two copies and
chooses the endpoints of the paths at random.  In the graph $G$ that
we construct in \cref{sub:compression-completion}, however, the
endpoints must be fixed before the colorings are counted, and the paths
of different constraints at the same copy of $T$ must use different
ports.  We therefore fix the endpoints once and for all by a finite
table of ports, used at every copy of $T$, and show that a random table
is good on average over the colorings.

Every vertex of $\widetilde H$ lies in at most three constraints, and we
number the constraints at each vertex by $1,2,3$.  We also orient every
constraint arbitrarily, from a \emph{tail} to a \emph{head}.  Put
$K_{\max}=\max_\varsigma K_\varsigma$, where the lengths $\ell_\varsigma$,
the numbers $K_\varsigma$ of paths and the constants $c_\varsigma$ are
given by \cref{lem:weak-tables} below.  A \emph{table} consists of lists
$(a^{[\iota]}_k)_{k\le K_{\max}}$ and $(b^{[\iota]}_k)_{k\le K_{\max}}$ of ports of $T$,
for $\iota=1,2,3$.  A constraint of sign $\varsigma$ that is the $\iota$th
constraint at its tail and the $\iota'$th constraint at its head is realized
by $K_\varsigma$ paths of length $\ell_\varsigma$, which join $a^{[\iota]}_k$ in
the copy of $T$ at the tail to $b^{[\iota']}_k$ in the copy at the head, for
$k=1,\ldots,K_\varsigma$.  The lists $a^{[\iota]}$ are used only at tails and
the lists $b^{[\iota]}$ only at heads, so in a random table the two ends of
every path are independent.

To measure the error on average over the colorings, we attach a
\emph{phase label} to every coloring of $T$.  A coloring in $\Omega_i$
gets the label $i$, and a coloring outside all $\Omega_i$ gets a
uniformly random label.  Formally, let $\Omega$ be the set of colorings
of $T$, and let $\rho$ be the probability measure on $\Omega\times[q]$
given by
\begin{align*}
 \rho(\sigma,i)=\frac{B^{m(\sigma)}}{Z_{q,B}(T)}\times
 \begin{cases}
 \one\{\sigma\in\Omega_i\},&\sigma\in\Omega_1\cup\cdots\cup\Omega_q,\\
 1/q,&\text{otherwise}.
 \end{cases}
\end{align*}
For $X=(\sigma,i)$ we write $\operatorname{lab}(X)=i$.  Recall that the
colorings of the interior of a path of length $\ell$ whose ends have
colors $x$ and $y$ have total weight $(W^\ell)_{xy}$.  For two labelled
colorings $X=(\sigma,i)$ and $Y=(\sigma',j)$ of $T$, we put
\begin{align*}
 \mathcal W_{\varsigma,\iota,\iota'}(X,Y)
 =c_\varsigma\prod_{k=1}^{K_\varsigma}
  \bigl(W^{\ell_\varsigma}\bigr)_{\sigma(a^{[\iota]}_k)\,\sigma'(b^{[\iota']}_k)},
\end{align*}
which is in proportion to the total weight of the colorings of the
interiors of the $K_\varsigma$ paths above.

\begin{lemma}\label{lem:weak-tables}
Let $\vartheta>0$.  There are $\eps\in(0,\lambda)$, a graph $T$ given by
\cref{prop:leaf-gadget} with this $\eps$, for each sign $\varsigma$
integers $\ell_\varsigma\ge3$ with $(-1)^{\ell_\varsigma}=\varsigma$ and
$K_\varsigma\ge1$ and a constant $c_\varsigma>0$, and a table whose
$6K_{\max}$ entries are pairwise distinct ports of $T$, such that the
following holds, with $\Omega_i$ and $\rho$ defined from this $T$ and
$\eps$.  For every sign $\varsigma$ and all $\iota,\iota'\in\{1,2,3\}$
\begin{align}\label{eq:table-L1}
 \E_{X,Y\sim\rho}
 \bigl|\mathcal W_{\varsigma,\iota,\iota'}(X,Y)
 -\e^{\varsigma\gamma_0\one\{\operatorname{lab}(X)=\operatorname{lab}(Y)\}}\bigr|<\vartheta,
\end{align}
where $X,Y$ are independent.  Moreover all values of $\mathcal W_{\varsigma,\iota,\iota'}$
lie in $[\e^{-\Lambda_0},\e^{\Lambda_0}]$, where $\Lambda_0$ is as in
\cref{lem:random-endpoints}.
\end{lemma}

\begin{proof}
Apply \cref{lem:random-endpoints} with $\vartheta/54$ in place of
$\vartheta$.  This gives $\ell_\varsigma$, $K_\varsigma$ and $c_\varsigma$
for both signs $\varsigma$ and a common $\eps$, and the last assertion
holds by \cref{lem:random-endpoints}.  Next choose $\delta>0$ with
$4\e^{\Lambda_0}\delta\le\vartheta/108$, and $N_0$ with
$(6K_{\max})^2/(2N_0)\le1/4$.  Let $T$ be given by
\cref{prop:leaf-gadget}, and let $\mathcal L$ be its set of ports, so
$\abs{\mathcal L}\ge N_0$.

Choose all entries of the six lists independently and uniformly from
$\mathcal L$.  Fix
$\varsigma,\iota,\iota'$ and two labelled colorings $X,Y$.  Suppose first that
the colorings of $X$ and $Y$ lie in $\Omega_i$ and $\Omega_j$, with
$i=\operatorname{lab}(X)$ and $j=\operatorname{lab}(Y)$.  The joined
ports $a^{[\iota]}_k,b^{[\iota']}_k$ for $k\le K_\varsigma$ are independent and uniform,
so \cref{lem:random-endpoints} gives
\begin{align*}
 \E\bigl|\mathcal W_{\varsigma,\iota,\iota'}(X,Y)-\e^{\varsigma\gamma_0\one\{i=j\}}\bigr|
 \le\frac{\vartheta}{54},
\end{align*}
where the expectation is over the random table.
The other pairs $(X,Y)$ have a coloring outside
$\Omega_1\cup\cdots\cup\Omega_q$, so they have
$\rho\otimes\rho$-probability at most $2\delta$, and for them the
difference is at most $2\e^{\Lambda_0}$.  Hence
\begin{align*}
 \E\,\E_{X,Y\sim\rho}
 \bigl|\mathcal W_{\varsigma,\iota,\iota'}(X,Y)-\e^{\varsigma\gamma_0\one\{\operatorname{lab}(X)=\operatorname{lab}(Y)\}}\bigr|
 \le\frac{2\vartheta}{108}+4\e^{\Lambda_0}\delta\le\frac{\vartheta}{36},
\end{align*}
where the outer expectation is over the random table and the inner one
over the labelled colorings.

Summing over the $18$ choices of $(\varsigma,\iota,\iota')$, the expected sum of
the left-hand sides of \eqref{eq:table-L1} over the random table is at
most $\vartheta/2$.  So by Markov's inequality, all $18$ of them are
below $\vartheta$ with probability at least $1/2$.  The six lists contain $6K_{\max}$ entries.
Two given entries coincide with probability $1/\abs{\mathcal L}$, and
there are at most $(6K_{\max})^2/2$ pairs of entries, so by the union
bound some two entries coincide with probability at most
$(6K_{\max})^2/(2\abs{\mathcal L})\le1/4$.  Hence some table has
pairwise distinct entries and satisfies \eqref{eq:table-L1}.
\end{proof}

\subsection{Completing the reduction}
\label{sub:compression-completion}

In this subsection we construct the graph $G$ and prove
\cref{prop:overview-compress}.  Here $T$, the numbers $\ell_\varsigma$,
$K_\varsigma$, $c_\varsigma$ and the table are given by
\cref{lem:weak-tables}, for a value of $\vartheta$ chosen in the proof
below.  Replace every vertex of $\widetilde H$ by a copy of $T$ as in
\cref{sub:weak-paths}.  For a
constraint of sign $\varsigma$ that is the $\iota$th constraint at its tail
and the $\iota'$th constraint at its head, connect the ports given by the
table of \cref{lem:weak-tables} by $K_\varsigma$ paths of length
$\ell_\varsigma$ with new interiors.  Call the resulting graph $G$ (see
\cref{fig:overview-compress}).

Recall from \cref{sub:signed-clones} that the constraints are the edges
of $\widetilde H$, with $\abs{E_=(\widetilde H)}$ equalities and
$\abs{E_{\ne}(\widetilde H)}$ inequalities.  Each $e\in E(\widetilde H)$
has a sign
$\varsigma(e)$, a tail $x_e\in V(\widetilde H)$ and a head $y_e\in V(\widetilde H)$, and it is the
$\iota(e)$th constraint at $x_e$ and the $\iota'(e)$th constraint at $y_e$, in
the numbering of \cref{sub:weak-paths}.  Let $(X_x)_{x\in V(\widetilde H)}$ be
independent labelled colorings of $T$ with law $\rho$, one for each copy
of $T$, and write $\E_{\rho^{\otimes V(\widetilde H)}}$ for the expectation over them.
For $e\in E(\widetilde H)$ put
\begin{align*}
 \mathcal W_e=\mathcal W_{\varsigma(e),\iota(e),\iota'(e)}(X_{x_e},X_{y_e}),\qquad
 \mathcal W^*_e=\e^{\varsigma(e)\gamma_0\one\{\operatorname{lab}(X_{x_e})=\operatorname{lab}(X_{y_e})\}}.
\end{align*}

Removing all path interiors from $G$ leaves $\abs{V(\widetilde H)}$ disjoint copies
of $T$.  Summing over the colors of the interiors, the paths of a
constraint $e$ contribute $c_{\varsigma(e)}^{-1}\mathcal W_e$, and we
write $c_\pm=c_{\pm1}$.  Since the first
marginal of $\rho$ is the normalized weight on the colorings of $T$,
\begin{align}\label{eq:physical-expectation}
 Z_{q,B}(G)
 =Z_{q,B}(T)^{\abs{V(\widetilde H)}}c_+^{-\abs{E_=(\widetilde H)}}c_-^{-\abs{E_{\ne}(\widetilde H)}}
  \E_{\rho^{\otimes V(\widetilde H)}}\prod_{e\in E(\widetilde H)}\mathcal W_e.
\end{align}
The labels do not enter $\mathcal W_e$, so they do not affect this identity.  On
the other hand, the labels are independent and uniform under
$\rho^{\otimes V(\widetilde H)}$.  Indeed, for each copy the label $i$ has
probability equal to the weight of $\Omega_i$ plus $1/q$ times the
weight outside $\Omega_1\cup\cdots\cup\Omega_q$, divided by
$Z_{q,B}(T)$, and this is $1/q$ because the sets $\Omega_i$ have
equal total weight.
By \eqref{eq:soft-signed-interactions},
$\e^{\gamma_0\one\{i=j\}}=\e^{\gamma_0}\psi_+(i,j)$ and
$\e^{-\gamma_0\one\{i=j\}}=\psi_-(i,j)$.  Hence, with $Z_{\rm soft}$ from
\cref{sub:signed-clones},
\begin{align}\label{eq:ideal-expectation}
\begin{split}
 \E_{\rho^{\otimes V(\widetilde H)}}\prod_{e\in E(\widetilde H)}\mathcal W^*_e
 &=q^{-\abs{V(\widetilde H)}}\e^{\gamma_0\abs{E_=(\widetilde H)}}
  \sum_{\sigma:V(\widetilde H)\to[q]}\prod_{e\in E(\widetilde H)}\psi_{\varsigma(e)}(\sigma(x_e),\sigma(y_e))\\
 &=q^{-\abs{V(\widetilde H)}}\e^{\gamma_0\abs{E_=(\widetilde H)}}Z_{\rm soft}.
\end{split}
\end{align}

To compare the two expectations, we replace the factors one at a time.
The following claim bounds the cost of one replacement.

\begin{claim}\label{lem:factor-replacement}
Let $\vartheta>0$.  For every $e\in E(\widetilde H)$, let $h_e$ and $h'_e$ be functions of
$(X_{x_e},X_{y_e})$ with values in $[\e^{-\Lambda_0},\e^{\Lambda_0}]$.
Suppose that $h_e=h'_e$ for all $e\in E(\widetilde H)$ except one constraint
$e_0$, and that
$\E_{X,Y\sim\rho}\abs{h_{e_0}(X,Y)-h'_{e_0}(X,Y)}\le\vartheta$, where $X$
and $Y$ are independent.  Then
\begin{align*}
 \Bigl|\log\E_{\rho^{\otimes V(\widetilde H)}}\prod_{e\in E(\widetilde H)}h_e
 -\log\E_{\rho^{\otimes V(\widetilde H)}}\prod_{e\in E(\widetilde H)}h'_e\Bigr|
 \le\e^{9\Lambda_0}\vartheta .
\end{align*}
\end{claim}

\begin{proof}
Write $x=x_{e_0}$ and $y=y_{e_0}$, and let all expectations be over
$\rho^{\otimes V(\widetilde H)}$.  Let $\Pi=\prod_{e\ne e_0}h_e$, and let $\Pi_{\rm out}$ be the product of
the factors $h_e$ with $x,y\notin e$.  Then $\Pi_{\rm out}$ does not
depend on $X_x,X_y$.  At most four factors other than $h_{e_0}$ involve
$x$ or $y$, so $\e^{-4\Lambda_0}\le\Pi/\Pi_{\rm out}\le\e^{4\Lambda_0}$.
So
\begin{align*}
 \E[\Pi\mid X_x,X_y]\le\e^{4\Lambda_0}\E\Pi_{\rm out}\le\e^{8\Lambda_0}\E\Pi
 \qquad\text{and}\qquad
 \E\prod_eh_e=\E\bigl[h_{e_0}(X_x,X_y)\,\E[\Pi\mid X_x,X_y]\bigr],
\end{align*}
and similarly for $h'$.  Hence
\begin{align*}
 \Bigl|\E\prod_eh_e-\E\prod_eh'_e\Bigr|
 \le\e^{8\Lambda_0}\E\Pi\cdot\vartheta
 \qquad\text{and}\qquad
 \min\Bigl\{\E\prod_eh_e,\ \E\prod_eh'_e\Bigr\}\ge\e^{-\Lambda_0}\E\Pi.
\end{align*}
Since $\abs{\log a-\log b}\le\abs{a-b}/\min\{a,b\}$ for $a,b>0$, this
proves the claim.
\end{proof}

We now prove \cref{prop:overview-compress}.

\begin{proof}[Proof of \cref{prop:overview-compress}]
Fix $\eta>0$, and let $H$ be an instance of $\#\mathrm{BipCol}(q)$.
Apply
\cref{lem:signed-softening} with $\delta=\eta/3$, and fix a rational
$\gamma_0$ satisfying it.  With $\Lambda_0=1+2\gamma_0/\lambda^2$ as in
\cref{lem:random-endpoints}, choose $\vartheta>0$ with
$3\e^{9\Lambda_0}\vartheta\le\eta/3$, and let $T$ and the table be given
by \cref{lem:weak-tables}.

Replace the factors $\mathcal W_e$ in
\eqref{eq:physical-expectation} by $\mathcal W^*_e$ one at a time.  All factors take values in $[\e^{-\Lambda_0},\e^{\Lambda_0}]$, by
\cref{lem:weak-tables} and since $\gamma_0\le\Lambda_0$, and the current
factor has $L^1$ error less than $\vartheta$ by \eqref{eq:table-L1}.  So
by \cref{lem:factor-replacement}, each replacement changes $\log$ of the
expectation by at most $\e^{9\Lambda_0}\vartheta$.  There are at most $3\abs{E(H)}$ factors, so
by the choice of $\vartheta$
\begin{align*}
 \E_{\rho^{\otimes V(\widetilde H)}}\prod_{e\in E(\widetilde H)}\mathcal W_e
 =\e^{\pm(\eta/3)\abs{E(H)}}\,\E_{\rho^{\otimes V(\widetilde H)}}\prod_{e\in E(\widetilde H)}\mathcal W^*_e.
\end{align*}
With \eqref{eq:physical-expectation} and \eqref{eq:ideal-expectation},
this gives $Z_{q,B}(G)=\e^{\pm(\eta/3)\abs{E(H)}}C(H)Z_{\rm soft}$,
where
\begin{align*}
 C(H)
 =\Bigl(\frac{Z_{q,B}(T)}q\Bigr)^{\abs{V(\widetilde H)}}
  \Bigl(\frac{\e^{\gamma_0}}{c_+}\Bigr)^{\abs{E_=(\widetilde H)}}\Bigl(\frac1{c_-}\Bigr)^{\abs{E_{\ne}(\widetilde H)}},
\end{align*}
and
\eqref{eq:signed-softening-result} with $\delta=\eta/3$ gives
$Z_{q,B}(G)=\e^{\pm(2\eta/3)s(H)}C(H)Z_q(H)$.

Every vertex of a copy of $T$ has degree at most
$\Delta$ in $T$.  Each port has degree one in $T$, and the
ports in the table are pairwise distinct, so a port is used by at most
one path even when one copy takes part in three constraints.  So its
degree in $G$ is at most two.  Path interiors have degree two.  Hence
$G$ has maximum degree at most $\Delta$.  All interiors are new and
$\ell_\varsigma\ge3$, so $G$ has no parallel edges.  An even path joins
two copies on the same side, as an equality does, and an odd path joins
copies on opposite sides, as an inequality does.  Hence $G$ is
bipartite.  For the fixed parameters $q,B,\Delta$ and $\eta$, we include
$T$, the integers $\ell_\varsigma,K_\varsigma$, and the table in the
description of the reduction.  Thus $G$ has
$O(\abs{V(\widetilde H)}+\abs{E(H)})=O(s(H))$ vertices and edges and can
be constructed deterministically in polynomial time.  So $G$ is an instance of
$\#\mathrm{Potts}(q,B,\Delta)$ with $s(G)\le Cs(H)$ for a constant
$C$ depending only on $q$, $B$, $\Delta$ and $\eta$.

The three bases in $C(H)$ are fixed positive real numbers.  Choose
positive rationals $\widetilde c_0,\widetilde c_+,\widetilde c_-$ such that
\begin{align*}
 \widetilde c_0=\e^{\pm\eta/15}\frac{Z_{q,B}(T)}q,\qquad
 \widetilde c_+=\e^{\pm\eta/15}\frac{\e^{\gamma_0}}{c_+},\qquad
 \widetilde c_-=\e^{\pm\eta/15}\frac1{c_-}.
\end{align*}
Include these rationals in the description of the reduction and put
\begin{align*}
 c(H)
 =\widetilde c_0^{\abs{V(\widetilde H)}}
  \widetilde c_+^{\,\abs{E_=(\widetilde H)}}\widetilde c_-^{\,\abs{E_{\ne}(\widetilde H)}}.
\end{align*}
This is a positive rational number computable in polynomial time.
Since $\abs{V(\widetilde H)}+\abs{E(\widetilde H)}\le 5s(H)$, we have
\begin{align*}
 c(H)=\e^{\pm(\eta/3)s(H)}C(H).
\end{align*}
Therefore $Z_{q,B}(G)=\e^{\pm\eta s(H)}c(H)Z_q(H)$, which proves
$\#\mathrm{BipCol}(q)\preccurlyeq_{\rm lin}\#\mathrm{Potts}(q,B,\Delta)$.
\end{proof}

\bibliographystyle{alpha}
\bibliography{refs}

\end{document}